\documentclass[pdflatex,sn-vancouver-num]{sn-jnl}

\usepackage{graphicx}%
\usepackage{multirow}%
\usepackage{amsmath,amssymb,amsfonts}%
\usepackage{amsthm}%
\usepackage{xcolor}%
\usepackage{textcomp}%
\usepackage{booktabs}%
\usepackage{algorithm}%
\usepackage{algorithmicx}%
\usepackage{algpseudocode}%
\usepackage{bookmark}%

\makeatletter
\renewcommand\normalsize{%
  \@setfontsize\normalsize\@xipt{13.6pt}%
  \abovedisplayskip 12\p@ \@plus2\p@ \@minus1\p@%
  \abovedisplayshortskip \z@ \@plus3\p@%
  \belowdisplayshortskip 3\p@ \@plus2\p@ \@minus3\p@%
  \belowdisplayskip \abovedisplayskip%
  \let\@listi\@listI}
\def\abstractfont{\reset@font\fontsize{10.5pt}{13pt}\selectfont\leftskip=0pt\rightskip=0pt\parfillskip=0pt plus 1fil}
\def\abstractheadfont{\reset@font\fontsize{11pt}{13pt}\bfseries\selectfont\titraggedcenter}
\def\keywordfont{\reset@font\fontsize{10pt}{12pt}\selectfont\leftskip=0pt\rightskip=0pt plus 0.5fil}
\makeatother
\normalsize
\begin{document}

\title[SSDr for spatial transcriptomics]{Spatially Smoothed Dimension Reduction in Spatial Transcriptomics Through Functional Embedding}

\author*[1]{\fnm{Chengyu} \sur{Du}}\email{cd29@illinois.edu}
\equalcont{These authors contributed equally to this work.}

\author[1]{\fnm{Zirui} \sur{Li}}
\equalcont{These authors contributed equally to this work.}

\author[2,3]{\fnm{Boyi} \sur{Guo}}

\author*[1]{\fnm{Ruoqing} \sur{Zhu}}\email{rqzhu@illinois.edu}

\affil[1]{\orgdiv{Department of Statistics}, \orgname{University of Illinois Urbana-Champaign}, \orgaddress{\city{Champaign}, \postcode{61820}, \state{Illinois}, \country{United States}}}

\affil[2]{\orgdiv{Department of Population Health Sciences, Division of Biostatistics}, \orgname{University of Utah}, \orgaddress{\city{Salt Lake City}, \postcode{84108}, \state{Utah}, \country{United States}}}

\affil[3]{\orgdiv{Department of Biomedical Engineering}, \orgname{University of Utah}, \orgaddress{\city{Salt Lake City}, \postcode{84108}, \state{Utah}, \country{United States}}}

\abstract{\textbf{Background:} Spatial transcriptomics profiles gene expression alongside physical tissue coordinates, yet standard dimension reduction methods such as principal component analysis rely solely on the single expression matrix. Leaving spatial information unmodeled exposes the resulting embeddings to measurement noise and abrupt local fluctuations, obscuring smooth biological variation across tissue.

\textbf{Results:} We present Spatially Smoothed Dimension Reduction (SSDr), a regularized framework that models gene expression through low-rank factorization while enforcing smoothness over spatial coordinates. We first formulate SSDr-F, which represents spot embeddings using a Gaussian-kernel expansion with a reproducing kernel Hilbert space (RKHS) penalty under squared Frobenius loss. Building on this framework, we develop SSDr-NN, which generalizes the principle to Poisson count modeling via a neural coordinate map with weighted spatial smoothing. In two simulation scenarios with 200 replicates each, SSDr-NN achieved mean adjusted Rand indices of 0.942 and 0.990 and the lowest proportion of spatially discordant labels among compared methods. Across 12 human dorsolateral prefrontal cortex (DLPFC) Visium sections, SSDr generated spatially coherent embeddings (mean Moran's $I$ of about 0.99, compared with 0.96 for SpatialPCA and 0.60 for PCA) that reflected layer structure.  Furthermore, we extend the methodology to Joint SSDr-F, which integrates multi-sample datasets through shared feature loadings, enabling direct cross-sample comparisons of spatial expression architecture.

\textbf{Conclusions:} SSDr yields smooth, low-dimensional representations for single- and multi-sample spatial transcriptomic analyses and is implemented in the open-source R package \texttt{ssdr}, available at \url{https://github.com/ChengyuRicardoDu/SSDr}.}

\keywords{Spatial transcriptomics, Dimension reduction, Spatial smoothing, Low-rank modeling, Reproducing kernel Hilbert space}

\maketitle

\section{Introduction}

Spatial transcriptomics enables the simultaneous quantification of gene expression and histological coordinates, mapping molecular heterogeneity directly onto tissue architecture \citep{Dries2021,Asp2020,Moses2022,Rao2021}. Due to high dimensionality, sparsity, and substantial technical noise \citep{Longo2021}, spatial transcriptomic workflows typically rely on dimension reduction as an essential preprocessing step for downstream visualization, spatial domain segmentation, and cell-type mapping. Standard techniques such as principal component analysis (PCA) summarize expression variation purely in transcriptomic space without incorporating spatial coordinates \citep{Hao2021}. Consequently, spatially adjacent spots with similar biological information can be mapped far apart, producing fragmented representations that obscure continuous tissue structures.

To mitigate these limitations, existing spatial methods integrate coordinate information at various analytical stages. Spatial clustering algorithms like BayesSpace incorporate spatial proximity through Markov random fields to regularize domain labels \citep{Zhao2021}. Graph-based models, including SpaGCN and SpaceFlow, construct spatial neighborhood graphs to jointly model gene expression, physical location, and histological images \citep{Hu2021,Ren2022}. Latent-factor frameworks such as SpatialPCA, MEFISTO, and non-negative spatial factorization utilize Gaussian process priors to model spatial dependencies among latent components \citep{Shang2022,Velten2022,Townes2023}. Our objective is to develop a unified framework that directly couples low-rank representation learning with functional spatial penalties.

We introduce Spatially Smoothed Dimension Reduction (SSDr), a spatially regularized dimension-reduction framework for estimating smooth, informative spot embeddings. The Frobenius formulation (SSDr-F) extends low-rank matrix approximation under squared Frobenius loss by expressing spot embeddings via a Gaussian-kernel expansion and controlling functional complexity with a reproducing kernel Hilbert space (RKHS) penalty \citep{Aronszajn1950,Wahba1990,Scholkopf2001,Hofmann2008}. To accommodate raw unique molecular identifier (UMI) count distributions, the neural count formulation (SSDr-NN) models expression via Poisson regression with a log link, leveraging a neural coordinate map to capture complex spatial trends alongside a weighted pairwise graph penalty to enforce spatial smoothness. Additionally, we extend the framework to Joint SSDr-F, which integrates multi-sample sections by estimating shared feature loadings while maintaining sample specific spatial embeddings.

We benchmark SSDr across two simulation scenarios and 12 human dorsolateral prefrontal cortex (DLPFC) Visium sections \citep{maynard2021transcriptome}, demonstrating its capacity to reconstruct layered cortical architecture, enforce spatial smoothness, and facilitate comparative multi-sample analyses.

\section{Methods}\label{sec:methodology}

\subsection{Overview of the SSDr framework}

SSDr models spot embeddings as functional representations over the spatial coordinates. SSDr-F achieves this through a low-rank matrix decomposition penalized by RKHS norms. SSDr-NN addresses raw count data directly by embedding a Poisson generalized linear model within a neural coordinate architecture. Both formulations enforce spatial smoothness while preserving biological heterogeneity.

\subsection{Frobenius formulation of SSDr (SSDr-F)}

SSDr-F incorporates spatial regularization into the classical low-rank matrix approximation framework underlying truncated Singular Value Decomposition (SVD). Let $X \in \mathbb{R}^{n \times p}$ denote a feature matrix measured across $n$ spatial spots and $p$ features. For a target rank $r$, SSDr-F models $X$ as
\[
X \approx U \Sigma V^\top,
\]
where $U \in \mathbb{R}^{n \times r}$ represents the spatial spot embedding, $\Sigma \in \mathbb{R}^{r \times r}$ is a diagonal matrix of component scale factors, and $V \in \mathbb{R}^{p \times r}$ contains feature loadings.

To parameterize spatial dependence, let $z_i \in \mathbb{R}^d$ denote the rescaled spatial coordinates of spot $i$. We construct an $n \times n$ Gaussian kernel matrix $K$ with entries
\[
K_{ij} = \exp\left( -\frac{\lVert z_i - z_j \rVert_2^2}{2\sigma^2} \right),
\]
where the bandwidth parameter $\sigma$ dictates the characteristic spatial scale of coordinate interactions. Each component function $u_k(\cdot)$ belongs to the RKHS $\mathcal{H}_K$ associated with kernel $K$ \citep{Aronszajn1950,Wahba1990,Scholkopf2001,Hofmann2008}. By the representer theorem, the embedding matrix can be parameterized as a linear expansion of kernel basis functions:
\[
u_k(z_i) = \sum_{j=1}^{n} K_{ij} A_{jk}, \qquad U = KA,
\]
where $A \in \mathbb{R}^{n \times r}$ represents the coefficient matrix to be estimated. This kernel parameterization allows $U$ to capture non-linear continuous spatial structures while maintaining a low-rank linear decomposition for expression features.

Substituting $U = KA$ yields the SSDr-F optimization objective:
\begin{equation}
\label{eq:objective}
\min_{A,\Sigma,V} \mathcal{L}(A,\Sigma,V) = \frac{1}{np} \left\lVert X - KA\Sigma V^\top \right\rVert_F^2 + \frac{\lambda}{n} \operatorname{tr}(A^\top K A), \qquad \lambda \ge 0,
\end{equation}
where the first term penalizes the mean squared reconstruction error of $X$, and the second term regularizes the functional complexity of the embedding via the sum of squared RKHS norms, $\operatorname{tr}(A^\top K A) = \sum_{k=1}^r \lVert u_k \rVert_{\mathcal{H}_K}^2$. Larger values of $\lambda$ give smoother embeddings.

Model parameters are estimated by alternating minimization, updating the kernel coefficients and feature loadings sequentially in blocks. At each iteration, the kernel coefficients $A$ are updated conditionally, followed by a least-squares update of the feature loadings $V$, whose columns are then rescaled to unit norm with the scale factors absorbed into $\Sigma$. Algorithm~\ref{alg:ssdr_frobenius} summarizes the optimization sequence and convergence criteria. Detailed mathematical derivations and parameter implementation details are provided in Supplementary Material, Sections~S1.1, S5.1, and S5.2.1.

\begin{algorithm}
\caption{SSDr-F fitting procedure}\label{alg:ssdr_frobenius}
\algrenewcommand{\algorithmicrequire}{\textbf{Input:}}
\algrenewcommand{\algorithmicensure}{\textbf{Output:}}
\begin{algorithmic}[1]
\Require Feature matrix $X\in\mathbb{R}^{n\times p}$; spatial coordinates $S\in\mathbb{R}^{n\times d}$; rank $r$; bandwidth $\sigma$; smoothness weight $\lambda$; maximum number of iterations $T$; relative tolerance $\tau$
\Ensure Spot embedding $U$, feature loadings $V$ and scale matrix $\Sigma$
\State Rescale $S$ and construct the Gaussian kernel $K$
\State Initialize $V$ and $\Sigma$ from the rank-$r$ SVD of $X$; set $\mathcal{L}_{\mathrm{best}}\gets\infty$
\For{$t=1,\ldots,T$}
    \State $A\gets 0$, \ $R\gets X$
    \For{$k=1,\ldots,r$} \Comment{update kernel coefficients}
        \State Solve $\bigl(\Sigma_{kk}K+\lambda p\,\Sigma_{kk}^{-1}I_n\bigr)A_{\cdot k}=RV_{\cdot k}$ for $A_{\cdot k}$
        \State $R\gets R-(KA_{\cdot k})\,\Sigma_{kk}V_{\cdot k}^{\top}$
    \EndFor
    \State $Z\gets KA\Sigma$, \ $V\gets X^{\top}Z\,(Z^{\top}Z)^{-1}$ \Comment{update loadings}
    \For{$k=1,\ldots,r$} \Comment{normalize loadings}
        \State $c_k\gets\lVert V_{\cdot k}\rVert_2$, \ $V_{\cdot k}\gets V_{\cdot k}/c_k$, \ $\Sigma_{kk}\gets c_k\Sigma_{kk}$
    \EndFor
    \State $\mathcal{L}_t\gets\mathcal{L}(A,\Sigma,V)$ in Eq.~\eqref{eq:objective}
    \If{$\mathcal{L}_t\ge\mathcal{L}_{\mathrm{best}}$ \textbf{or} $(\mathcal{L}_{\mathrm{best}}-\mathcal{L}_t)/\mathcal{L}_{\mathrm{best}}<\tau$}
        \State \textbf{break} \Comment{keep the previously accepted fit}
    \EndIf
    \State $(\widehat A,\widehat\Sigma,\widehat V)\gets(A,\Sigma,V)$, \ $\mathcal{L}_{\mathrm{best}}\gets\mathcal{L}_t$
\EndFor
\State \Return $U=K\widehat A$, \ $V=\widehat V$, \ $\Sigma=\widehat\Sigma$
\end{algorithmic}
\end{algorithm}

\subsection{Neural count formulation of SSDr (SSDr-NN)}
\label{subsec:ssdr_nn}

To account for the discrete, non-negative nature and overdispersion of raw sequencing data without prior normalization transforms, SSDr-NN integrates neural spatial coordinate mapping directly into a Poisson regression framework. Let $X \in \mathbb{N}_0^{n \times p}$ denote the raw UMI count matrix for $n$ spots across $p$ selected features, and let $S \in \mathbb{R}^{n \times d}$ represent the spatial coordinates. Spatial coordinates are min--max rescaled to $[0,1]^d$, denoted as $\tilde{S}$. An uncentered continuous spot representation $U_{\mathrm{raw}} \in \mathbb{R}^{n \times r}$ is generated by a multi-layer perceptron (MLP) $f_\theta: \mathbb{R}^d \to \mathbb{R}^r$ parameterized by weights $\theta$:
\[
U_{\mathrm{raw}} = f_\theta(\tilde{S}).
\]

To ensure model identifiability, SSDr-NN imposes zero-mean constraints on the parameter space: spot embeddings $U$, gene loadings $V$, and baseline main effects ($\alpha$ and $\beta$) are centered across their respective dimensions. These constraints uniquely separate additive spot and gene main effects from structured latent variation. Under this parameterization, the Poisson log-mean model is specified as:
\begin{equation}
\label{eq:nn_eta}
X_{ij} \sim \mathrm{Poisson}(\mu_{ij}), \qquad \log \mu_{ij} = \eta_{ij} = b_0 + \alpha_i + \beta_j + (U \Sigma V^\top)_{ij},
\end{equation}
where $b_0 \in \mathbb{R}$ represents the global intercept, $\alpha_i$ accounts for spot-specific sequencing depth variations, $\beta_j$ reflects baseline gene expression abundance, and $U \Sigma V^\top$ models low-rank, spatially structured interactions.

Parameter estimation minimizes the negative Poisson log-likelihood combined with a graph-based spatial smoothness penalty. The negative log-likelihood is expressed as:
\[
\mathcal{L}_{\mathrm{NLL}} = \frac{1}{np} \sum_{i=1}^{n}\sum_{j=1}^{p} \left( \mu_{ij} - X_{ij}\eta_{ij} \right).
\]
Smoothness is enforced via a Gaussian spatial weight matrix $W \in \mathbb{R}^{n \times n}$. Based on normalized coordinates $\tilde{S}$, pairwise weights are defined as:
\[
\widetilde{W}_{ij} = \begin{cases} \exp\left( -\frac{\lVert \tilde{S}_{i*} - \tilde{S}_{j*} \rVert_2^2}{2\sigma_{\mathrm{nb}}^2} \right), & i \neq j, \\[6pt] 0, & i = j, \end{cases} \qquad W_{ij} = \frac{\widetilde{W}_{ij}}{\sum_{\ell=1}^n \widetilde{W}_{i\ell}},
\]
where $\sigma_{\mathrm{nb}}$ controls the spatial neighborhood bandwidth. The complete SSDr-NN objective function combines likelihood minimization with weighted pairwise smoothing:
\begin{equation}
\label{eq:nn_obj}
\begin{aligned}
\mathcal{P}_{\mathrm{smooth}}(U) &= \frac{1}{n} \sum_{i=1}^n \sum_{j=1}^n W_{ij} \lVert U_{i*} - U_{j*} \rVert_2^2, \\
\mathcal{F} &= \mathcal{L}_{\mathrm{NLL}} + \lambda_{\mathrm{smooth}} \mathcal{P}_{\mathrm{smooth}}(U), \qquad \lambda_{\mathrm{smooth}} \ge 0,
\end{aligned}
\end{equation}
where $\lambda_{\mathrm{smooth}}$ regulates the strength of spatial smoothness relative to count reconstruction. The non-convex objective $\mathcal{F}$ is optimized using the Adam optimizer \citep{Kingma2015} (Supplementary Material, Section~S1.2 and Algorithm~S2).

\section{Results}\label{sec:results}

\subsection{Simulation studies}\label{sec:simulation}

We evaluated spatial domain recovery across two simulation settings designed to test robustness under distinct noise structures and domain topologies. Scenario~1 evaluated domain recovery under fixed domain geometry with independent negative binomial noise, whereas Scenario~2 evaluated performance under flexible spatial boundaries with resampled empirical expression matrices.

\subsubsection{Scenario 1: Negative binomial simulation with a fixed domain layout}\label{subsec:sim_sharp}

We simulated a $50 \times 50$ spatial grid ($n = 2{,}500$ spots) partitioned into seven distinct vertical domains with sharp expression boundaries. A total of $p = 300$ features were generated: each domain contained 15 specific marker genes with a mean count of 2 within the domain and 1 elsewhere, while non-marker genes maintained a constant mean count of 1. Counts were independently sampled from a negative binomial distribution with a size parameter of 0.5 to introduce substantial overdispersion.

\subsubsection{Scenario 2: DLPFC expression resampling with variable domain layouts}\label{subsec:sim_bootstrap}

To reflect the complex expression variance and spatial geometry of biological tissue, Scenario~2 resampled empirical expression profiles from a reference pool of 2,500 Visium spots across 500 highly variable genes from human DLPFC data \citep{maynard2021transcriptome}. For each simulated dataset, domain boundaries were dynamically generated on a $50 \times 50$ grid by stochastically perturbing four domain centers corresponding to Layer~1, Layer~3, Layer~5, and white matter. For each synthetic spot, its 500-gene count profile was sampled with replacement from reference spots within the corresponding domain.

\subsubsection{Evaluation protocol}\label{subsec:sim_protocol}

Each simulation scenario comprised 40 pilot datasets for hyperparameter selection and 200 independent evaluation datasets. SSDr-F and SSDr-NN were benchmarked against standard non-spatial PCA, as well as spatial methods SpatialPCA and BayesSpace. Spatial domains were inferred via $k$-means clustering on embeddings for PCA, SSDr-F, and SSDr-NN, whereas SpatialPCA and BayesSpace were executed according to their published pipelines.

Clustering performance was quantified using three complementary metrics: Adjusted Rand Index (ARI) to measure partition accuracy against ground truth labels; Spatial Chaos score (CHAOS) to evaluate spatial dispersion within identified clusters \citep{Shang2022}; and Percentage of Abnormal Spots (PAS) to quantify local label heterogeneity (defined as the proportion of spots whose label differs from at least six of their ten nearest spatial neighbors). Boxplots summarizing metric distributions across 200 replicates are presented in Figure~\ref{fig:1}, with numerical means and 95\% bootstrap confidence intervals reported in Supplementary Material, Table~S1.

\subsubsection{Simulation results}\label{subsec:sim_results}

\begin{figure}[!htbp]
  \centering
  \includegraphics[width=\textwidth]{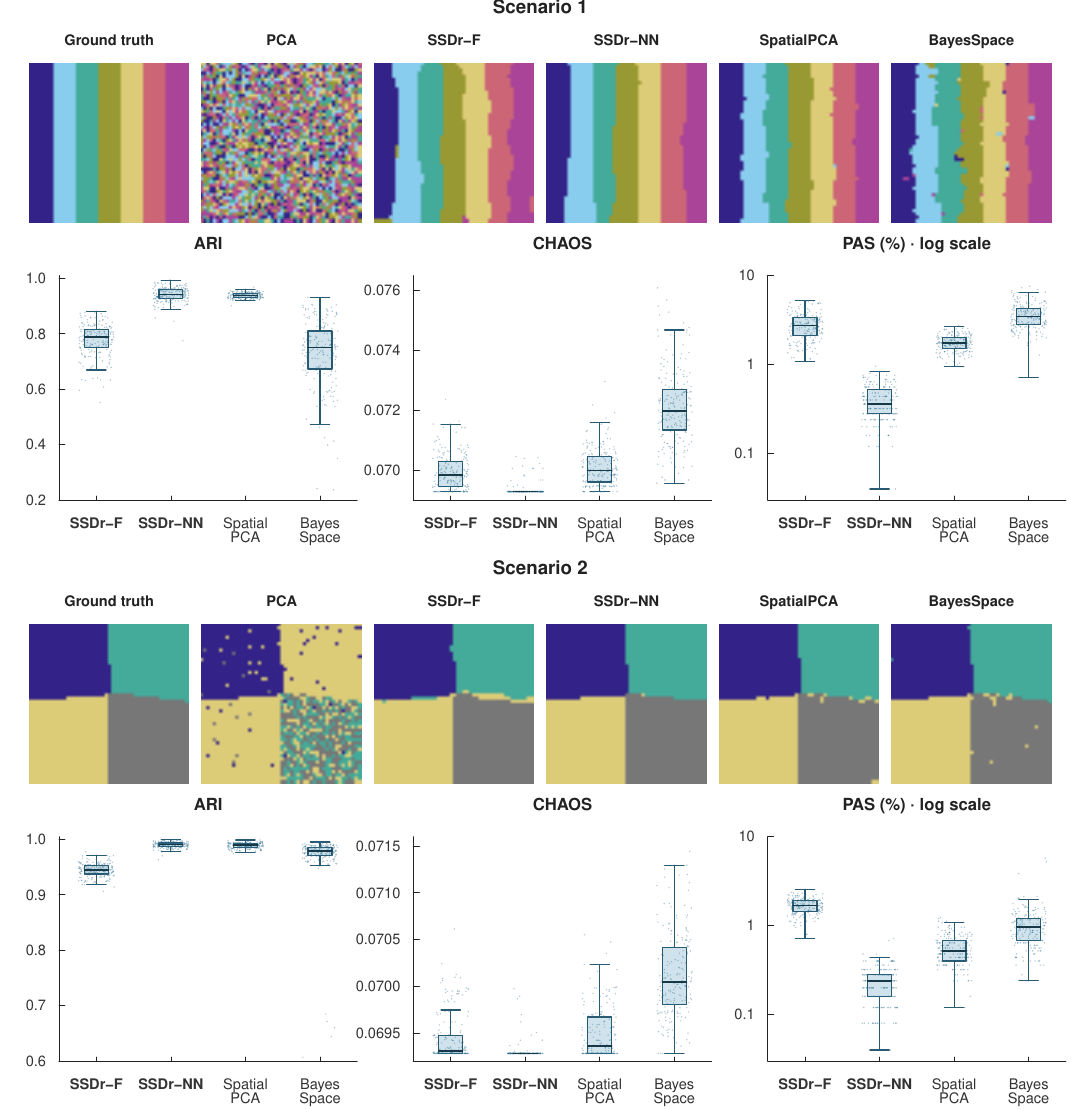}
    \caption{\textbf{Spatial domain recovery in two simulation scenarios.} Top, Scenario~1; bottom, Scenario~2. Maps show the true domains and the domains inferred by each method for one randomly selected evaluation replicate. Boxplots show ARI (higher is better), CHAOS and PAS (lower is better) across 200 evaluation replicates per scenario.}
  \label{fig:1}
\end{figure}

Across both simulation benchmarks, both SSDr formulations demonstrated robust spatial domain recovery and continuous spatial smoothing (Figure~\ref{fig:1}; Supplementary Material, Table~S1). In Scenario~1, both formulations effectively reconstructed the simulated domain boundaries from discrete counts, with SSDr-NN achieving a mean ARI of 0.942 (mean PAS = 0.406\%) and SSDr-F achieving a mean ARI of 0.777 (mean PAS = 2.82\%). The strong performance of SSDr-NN in this scenario reflects the natural alignment between its Poisson likelihood and the discrete, overdispersed count data.

In Scenario~2, both SSDr formulations consistently captured dynamic domain boundaries across varying spatial layouts, yielding mean ARIs of 0.945 for SSDr-F and 0.990 for SSDr-NN. Notably, both formulations achieved domain concordance comparable to SpatialPCA while substantially reducing local label discordance (low PAS scores), demonstrating their ability to delineate clear spatial boundaries without over smoothing spatial transitions.

\subsection{Real data application}\label{sec:real_data}

To evaluate performance on biological tissue with established anatomical structures, we analyzed 12 human dorsolateral prefrontal cortex (DLPFC) Visium sections spanning three neurotypical adult donors \citep{maynard2021transcriptome}. Expert manual histological annotations of cortical layers (Layers 1--6) and white matter served as the benchmark reference.

\subsubsection{Spatial organization of single-sample SSDr embeddings}\label{subsec:smoothness}

\begin{figure}[!htbp]
  \centering
  \includegraphics[width=\textwidth]{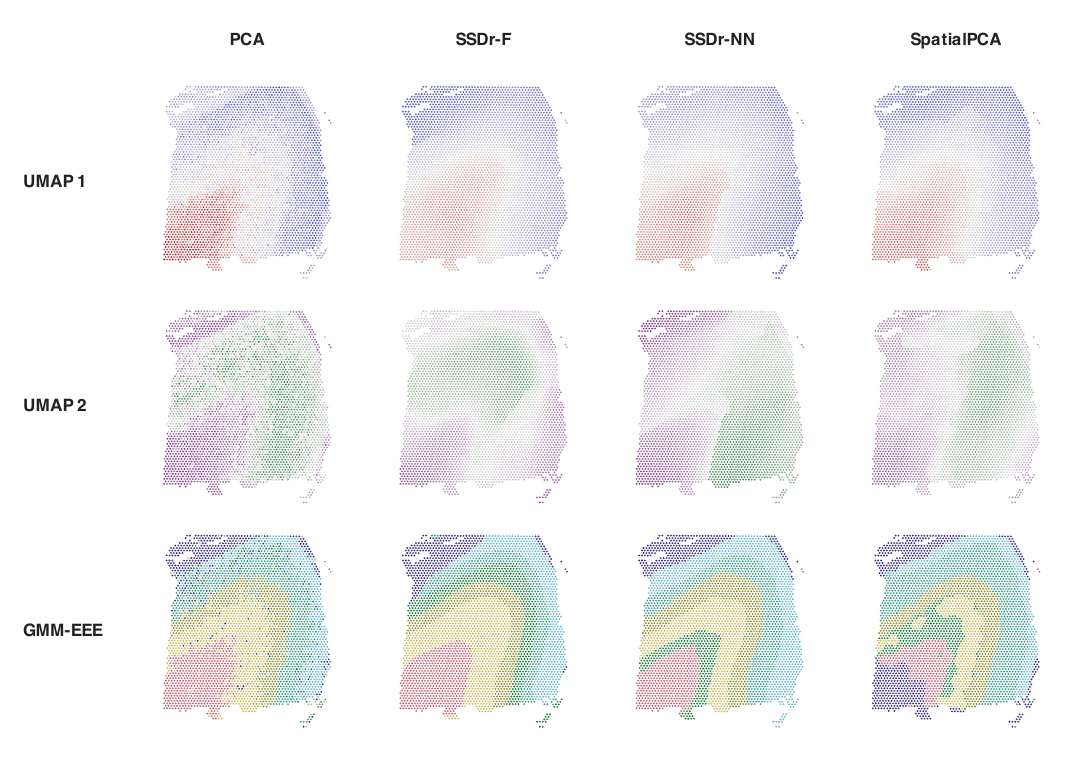}
  \caption{\textbf{Spatial organization of embeddings in DLPFC section 151673.} For PCA, SSDr-F, SSDr-NN and SpatialPCA, figure shows the first and second UMAP coordinates of each spot and the Gaussian mixture model clusters.}
  \label{fig:2}
\end{figure}

In representative section 151673, embeddings from SSDr-F and SSDr-NN reflected the anatomical layer structure (Figure~\ref{fig:2}). Uniform Manifold Approximation and Projection (UMAP) projections \cite{McInnes2018} showed smooth transitions that followed the cortical layers, and Gaussian mixture model clustering \cite{Scrucca2016} recovered the main layer boundaries of the manual annotation (Supplementary Material, Section~S5.3).

Across all 12 sections, SSDr embeddings were more spatially coherent than those of the other methods: the mean Moran's $I$ of the first five components was 0.99 for both SSDr-F and SSDr-NN, compared with 0.96 for SpatialPCA and 0.60 for PCA (Supplementary Material, Table~S3; component-wise values for section 151673 in Table~S4). Clustering accuracy against the manual annotation was similar for SSDr-F and SpatialPCA (mean ARI 0.43 for SSDr-F and 0.45 for SpatialPCA), whereas SSDr-NN was less accurate on average (0.36) and varied more across sections. Between the two SSDr formulations, SSDr-NN exhibited higher structural concordance with annotated layers in sections 151508, 151509, and 151675, whereas SSDr-F yielded superior layer separation in sections 151669 and 151672 (Supplementary Material, Figures~S1--S3).

\subsection{Joint SSDr-F: a multi-sample extension}\label{sec:joint_ssdr_f}

Multi-sample spatial transcriptomic studies require dimension reduction frameworks capable of identifying shared biological variation while preserving sample-specific spatial topographies. Joint SSDr-F addresses this by learning a common feature loading matrix $V$ across multiple tissue sections, leveraging shared transcriptomic structure to enhance signal detection in individual samples while allowing each section to retain a unique spatial embedding $U_s$.

\subsubsection{Model}\label{subsec:joint_ssdr_f}

Consider $S$ related samples, where $Y_s \in \mathbb{R}^{n_s \times p}$ denotes the feature matrix for sample $s$ containing $n_s$ spots measured across $p$ shared features. For a target rank $r$, Joint SSDr-F factorizes each sample matrix as:
\begin{equation}
\label{eq:joint_model}
\begin{aligned}
Y_s &\approx \mathbf{1}_{n_s} m_s^\top + U_s V^\top, \\
\mathbf{1}_{n_s}^{\top} U_s &= 0, \qquad V^\top V = I_r.
\end{aligned}
\end{equation}
Here, $m_s \in \mathbb{R}^p$ represents the sample-specific mean expression vector, $V \in \mathbb{R}^{p \times r}$ is the shared loading matrix constrained by $V^\top V = I_r$, and $U_s \in \mathbb{R}^{n_s \times r}$ denotes the sample-specific spatial embedding. The centering constraint $\mathbf{1}_{n_s}^{\top} U_s = 0$ isolates spatial variation from sample baseline shifts, while the column orthogonality of $V$ permits $U_s$ to directly capture sample-specific component amplitudes without requiring a separate scale matrix $\Sigma$.

Let $M_s = I_{n_s} - n_s^{-1} \mathbf{1}_{n_s} \mathbf{1}_{n_s}^\top$ denote the spot centering operator. We model spatial variation within sample $s$ on centered features $X_s = M_s Y_s$ via the kernel expansion $U_s = K_s A_s$, where $K_s = M_s \widetilde{K}_s M_s$ is the centered Gaussian kernel matrix. Joint SSDr-F minimizes the joint regularized objective:
\begin{equation}
\label{eq:joint_objective}
\mathcal{J}(\{A_s\}_{s=1}^S,V)=\frac{1}{S}\sum_{s=1}^S\left\{\frac{1}{n_s p}\left\lVert X_s-K_sA_sV^\top\right\rVert_F^2+\frac{\lambda}{n_s}\operatorname{tr}(A_s^\top K_sA_s)\right\},\quad V^\top V=I_r.
\end{equation}
By averaging loss functions across samples, Joint SSDr-F assigns equal weight to each tissue section during shared feature space estimation. The optimal coefficient matrices $A_s$ can be expressed analytically as functions of $V$, reducing objective~\eqref{eq:joint_objective} to an efficient global eigenvalue problem for $\widehat{V}$, from which sample embeddings $\widehat{U}_s$ are subsequently recovered (Supplementary Material, Section~S1.3 and Algorithm~S3).

\subsubsection{Shared-axis analysis of DLPFC sections}\label{subsec:joint_dlpfc}

\begin{figure}[!htbp]
  \centering
  \includegraphics[width=\textwidth]{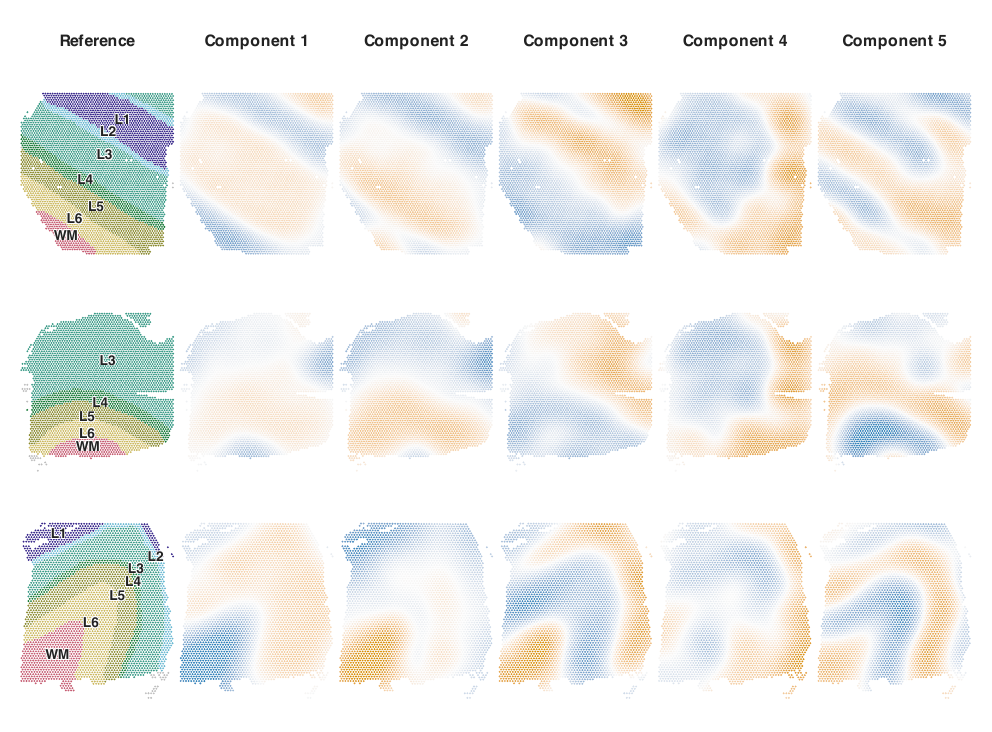}
  \caption{\textbf{Joint SSDr-F analysis of the 12 DLPFC sections.} Rows show sections 151508, 151669, and 151673 from top to bottom. Columns show the manual layer annotation followed by the five Joint SSDr-F components. }
  \label{fig:3}
\end{figure}

When applied across the 12 DLPFC sections, Joint SSDr-F projected the samples into a shared factor space (Figure~\ref{fig:3}; Supplementary Material, Figures~S4--S6). Inferred components recovered cortical laminar patterns that corresponded to reference layer annotations across donors. By enforcing shared loading directions, Joint SSDr-F facilitates quantitative comparison of spatial patterns and signal intensities across samples.

\section{Discussion}
\label{sec:discussion}

SSDr provides a flexible, mathematically grounded framework for spatially regularized dimension reduction in spatial transcriptomics. By coupling low-rank matrix factorizations with continuous spatial regularization—either via RKHS kernel expansions (SSDr-F) or neural coordinate mappings (SSDr-NN)—SSDr generates embeddings that preserve anatomical organization while suppressing technical noise.

Our benchmark evaluations highlight distinct practical advantages for each formulation. SSDr-F offers closed-form conditional updates and computational convergence, rendering it highly effective for normalized expression matrices or reduced principal component representations. In contrast, SSDr-NN operates directly on raw UMI counts within a Poisson likelihood framework, providing robustness in settings with overdispersion or non-Gaussian count distributions, as evidenced by its performance in Scenario~1 simulations.

Furthermore, Joint SSDr-F addresses a key challenge in multi-sample spatial analysis by projecting disparate tissue sections onto a shared feature loading space. Because the loadings are estimated from all sections together, Joint SSDr-F can borrow strength across replicates, which may help recover spatial patterns that are weak in any single section.

This study has several limitations. First, SSDr was evaluated only on Visium data, and real-data benchmarking was limited to the DLPFC; its behavior on higher-resolution or single-cell platforms (e.g., Visium HD, Slide-seq, Xenium) remains to be assessed. Second, the Gaussian kernel imposes a single smoothing scale across the tissue and may attenuate small structures or  boundaries. Finally, non-convex objective of SSDr-NN led to more variable performance accuracy across sections. 

Future methodological work can build on the structural flexibility of the SSDr framework. First, the parameterization of the penalty weight ($\lambda$) and spatial bandwidth ($\sigma$) provides granular control over spatial smoothing scales. This functional formulation naturally extends to alternative spatial representations, such as anisotropic kernels, thin-plate splines, or graph-based kernels, to capture non-stationary spatial processes and irregular tissue geometries. Second, because SSDr extracts the primary smooth spatial signal into a low-rank representation, the residual matrix $R = X - \widehat{X}$ contains the variation that is not explained by smooth tissue-scale structure. Analyzing these residuals provides a principled avenue for downstream spatial analysis, enabling the identification of localized microenvironmental variations or residual spatially variable genes that operate independently of tissue architecture.

\section{Conclusions}
\label{sec:conclusion}

SSDr bridges low-rank representation learning and spatially regularized modeling for spatial transcriptomics. Through its Frobenius (SSDr-F), neural count (SSDr-NN), and multi-sample (Joint SSDr-F) formulations, the framework produces smooth, biologically interpretable spot embeddings. All proposed methods are implemented in the open-source R package \texttt{ssdr} to support downstream spatial transcriptomic analyses.

\backmatter

\bmhead{Supplementary information}
The Supplementary Material, including supplementary methods, tables and figures, follows the main manuscript.

\bmhead{Acknowledgements}
The authors thank the Lieber Institute for Brain Development for making the human dorsolateral prefrontal cortex (DLPFC) Visium dataset publicly available through the \texttt{spatialLIBD} resource \cite{maynard2021transcriptome}. 

\section*{Declarations}

\bmhead{Funding}
This work was not supported by any specific funding source.

\bmhead{Competing interests}
The authors declare that they have no competing interests.

\bmhead{Data availability}
The human DLPFC Visium data analyzed in this study are publicly available through the \texttt{spatialLIBD} resource (\url{https://research.libd.org/spatialLIBD/}). 

\bmhead{Code availability}
The \texttt{ssdr} R package is available at \url{https://github.com/ChengyuRicardoDu/SSDr}. Scripts that reproduce all simulations and figures are available at \url{https://github.com/ChengyuRicardoDu/SSDr-analysis}.

\bmhead{Author contribution}
C.D.\ and Z.L.\ developed the methodology and implemented the software. C.D.\ conducted the real data experiments and simulation studies. Z.L.\ derived the mathematical formulations. B.G.\ provided guidance on spatial transcriptomics analysis. R.Z.\ conceived and supervised the project. C.D.\ and Z.L.\ wrote the manuscript. All authors reviewed and approved the final manuscript.

\bibliography{references}

@article{Aronszajn1950,
  author = {Aronszajn, N.}, title = {Theory of reproducing kernels},
  journal = {Trans Am Math Soc}, year = {1950}, volume = {68}, pages = {337--404}}

@article{Asp2020,
  author = {Asp, M. and Bergenstr{\aa}hle, J. and Lundeberg, J.},
  title = {Spatially resolved transcriptomes---next generation tools for tissue exploration},
  journal = {BioEssays}, year = {2020}, volume = {42}, pages = {e1900221}}

@article{Dries2021,
  author = {Dries, R. and Zhu, Q. and Dong, R. and others},
  title = {Giotto: a toolbox for integrative analysis and visualization of spatial expression data},
  journal = {Genome Biol}, year = {2021}, volume = {22}, pages = {78}}

@article{Hao2021,
  author = {Hao, Y. and Hao, S. and Andersen-Nissen, E. and others},
  title = {Integrated analysis of multimodal single-cell data},
  journal = {Cell}, year = {2021}, volume = {184}, pages = {3573--3587.e29}}

@article{Hofmann2008,
  author = {Hofmann, T. and Sch{\"o}lkopf, B. and Smola, A. J.},
  title = {Kernel methods in machine learning},
  journal = {Ann Stat}, year = {2008}, volume = {36}, pages = {1171--1220}}

@article{Hu2021,
  author = {Hu, J. and Li, X. and Coleman, K. and others},
  title = {{SpaGCN}: integrating gene expression, spatial location and histology to identify spatial domains and spatially variable genes by graph convolutional network},
  journal = {Nat Methods}, year = {2021}, volume = {18}, pages = {1342--1351}}

@inproceedings{Kingma2015,
  author = {Kingma, D. P. and Ba, J.},
  title = {Adam: a method for stochastic optimization},
  booktitle = {3rd International Conference on Learning Representations (ICLR 2015)}, address = {San Diego, CA}, year = {2015},
  url = {https://arxiv.org/abs/1412.6980}}

@article{Longo2021,
  author = {Longo, S. K. and Guo, M. G. and Ji, A. L. and others},
  title = {Integrating single-cell and spatial transcriptomics to elucidate intercellular tissue dynamics},
  journal = {Nat Rev Genet}, year = {2021}, volume = {22}, pages = {627--644}}

@article{maynard2021transcriptome,
  author = {Maynard, K. R. and Collado-Torres, L. and Weber, L. M. and others},
  title = {Transcriptome-scale spatial gene expression in the human dorsolateral prefrontal cortex},
  journal = {Nat Neurosci}, year = {2021}, volume = {24}, pages = {425--436}}

@article{McInnes2018,
  author = {McInnes, L. and Healy, J. and Saul, N. and others},
  title = {{UMAP}: Uniform Manifold Approximation and Projection},
  journal = {J Open Source Softw}, year = {2018}, volume = {3}, pages = {861}}

@article{Moses2022,
  author = {Moses, L. and Pachter, L.}, title = {Museum of spatial transcriptomics},
  journal = {Nat Methods}, year = {2022}, volume = {19}, pages = {534--546}}

@article{Rao2021,
  author = {Rao, A. and Barkley, D. and Fran{\c{c}}a, G. S. and others},
  title = {Exploring tissue architecture using spatial transcriptomics},
  journal = {Nature}, year = {2021}, volume = {596}, pages = {211--220}}

@article{Ren2022,
  author = {Ren, H. and Walker, B. L. and Cang, Z. and others},
  title = {Identifying multicellular spatiotemporal organization of cells with {SpaceFlow}},
  journal = {Nat Commun}, year = {2022}, volume = {13}, pages = {4076}}

@book{Scholkopf2001,
  author = {Sch{\"o}lkopf, B. and Smola, A. J.},
  title = {Learning with Kernels: Support Vector Machines, Regularization, Optimization, and Beyond},
  publisher = {MIT Press}, address = {Cambridge, MA}, year = {2001}}

@article{Scrucca2016,
  author = {Scrucca, L. and Fop, M. and Murphy, T. B. and others},
  title = {mclust 5: clustering, classification and density estimation using {Gaussian} finite mixture models},
  journal = {R J}, year = {2016}, volume = {8}, pages = {289--317}}

@article{Shang2022,
  author = {Shang, L. and Zhou, X.},
  title = {Spatially aware dimension reduction for spatial transcriptomics},
  journal = {Nat Commun}, year = {2022}, volume = {13}, pages = {7203}}

@article{Townes2023,
  author = {Townes, F. W. and Engelhardt, B. E.},
  title = {Nonnegative spatial factorization applied to spatial genomics},
  journal = {Nat Methods}, year = {2023}, volume = {20}, pages = {229--238}}

@article{Velten2022,
  author = {Velten, B. and Braunger, J. M. and Argelaguet, R. and others},
  title = {Identifying temporal and spatial patterns of variation from multimodal data using {MEFISTO}},
  journal = {Nat Methods}, year = {2022}, volume = {19}, pages = {179--186}}

@book{Wahba1990,
  author = {Wahba, G.}, title = {Spline Models for Observational Data},
  publisher = {Society for Industrial and Applied Mathematics}, address = {Philadelphia, PA}, year = {1990}}

@article{Zhao2021,
  author = {Zhao, E. and Stone, M. R. and Ren, X. and others},
  title = {Spatial transcriptomics at subspot resolution with {BayesSpace}},
  journal = {Nat Biotechnol}, year = {2021}, volume = {39}, pages = {1375--1384}}

\end{document}


\maketitle

\section{Supplementary Methods}\label{supp:sec:methods}

\subsection{Frobenius Formulation of SSDr (SSDr-F)}\label{supp:sec:ssdrf}

SSDr-F takes as input a feature matrix \(X\in\mathbb{R}^{n\times p}\) and the tissue coordinates \(S\in\mathbb{R}^{n\times d}\) of the same \(n\) spots. SSDr-F fits all supplied values under squared Frobenius loss and represents each component by a Gaussian kernel expansion over tissue coordinates. To make the bandwidth \(\sigma\) comparable across tissues, we first rescale all coordinates with a single global min--max transformation:
\begin{equation}
z_{iq}
=
\frac{S_{iq}-s_{\min}}{s_{\max}-s_{\min}},
\qquad
s_{\min}=\min_{i,q}S_{iq},
\quad
s_{\max}=\max_{i,q}S_{iq},
\label{supp:eq:ssdrf_coordinates}
\end{equation}
and constructs the symmetric Gaussian kernel
\begin{equation}
K_{ij}
=
\exp\left(
-\frac{\lVert z_i-z_j\rVert_2^2}{2\sigma^2}
\right).
\label{supp:eq:ssdrf_kernel}
\end{equation}

For a target rank \(r\), let \(A\in\mathbb{R}^{n\times r}\) contain the kernel coefficients and define the spot embedding as \(U=KA\). Let \(V\in\mathbb{R}^{p\times r}\) denote the feature-loading matrix and let \(\Sigma\in\mathbb{R}^{r\times r}\) be a diagonal component-scale matrix. SSDr-F estimates these quantities by minimizing
\begin{equation}
\mathcal{L}(A,\Sigma,V)
=
\frac{1}{np}
\left\lVert
X-KA\Sigma V^\top
\right\rVert_F^2
+
\frac{\lambda}{n}\operatorname{tr}(A^\top K A).
\label{supp:eq:ssdrf_objective}
\end{equation}

We minimize Eq.~\eqref{supp:eq:ssdrf_objective} by block coordinate descent. \(V\) and \(\Sigma\) are initialized from the rank-\(r\) SVD of \(X\); each outer iteration then updates the kernel coefficients one component at a time, in the order \(k=1,\ldots,r\), starting from \(A=0\) and residual \(R_1=X\). Let \(v_k=V_{\cdot k}\) and \(d_k=\Sigma_{kk}\).  The SVD initialization gives \(v_k^\top v_k=1\), and this unit norm is restored after each nonzero loading update. With \(V\) and \(\Sigma\) fixed, the \(k\)th coefficient update uses
\begin{equation}
\ell_k(a_k)
=
\frac{1}{np}
\left\lVert R_k-d_k(Ka_k)v_k^\top\right\rVert_F^2
+
\frac{\lambda}{n}a_k^\top K a_k.
\label{supp:eq:ssdrf_component_objective}
\end{equation}
Because $K$ is symmetric and $v_k^\top v_k=1$, its gradient is
\begin{equation}
\nabla_{a_k}\ell_k(a_k)
=
\frac{2}{np}K
\left(
-d_kR_kv_k+d_k^2Ka_k+\lambda p\,a_k
\right).
\label{supp:eq:ssdrf_component_gradient}
\end{equation}
Setting the parenthesized term to zero gives the update equation
\begin{equation}
\left(d_kK+\lambda p\,d_k^{-1}I_n\right)a_k
=
R_kv_k.
\label{supp:eq:ssdrf_a_update}
\end{equation}
After solving for $a_k$, set $A_{\cdot k}=a_k$ and update the residual:
\begin{equation}
R_{k+1}
=
R_k-(Ka_k)(d_kv_k^\top).
\label{supp:eq:ssdrf_residual_update}
\end{equation}
After these updates for $k=1,\ldots,r$, the embedding is $U=KA$.

With $A$ and $\Sigma$ fixed, define $Z=KA\Sigma$. The conditional least-squares problem for $V$ has the normal equations
\begin{equation}
\begin{aligned}
M&=Z^\top Z
=\Sigma^\top A^\top K^\top K A\Sigma,\\
B&=X^\top Z
=X^\top K A\Sigma,\\
VM&=B.
\end{aligned}
\label{supp:eq:ssdrf_v_update}
\end{equation}
After solving $VM=B$, we normalize each column of $V$ and absorb its norm into $\Sigma$ using
\begin{equation}
c_k=\lVert V_{\cdot k}\rVert_2,
\qquad
V_{\cdot k}\leftarrow V_{\cdot k}/c_k,
\qquad
\Sigma_{kk}\leftarrow c_k\Sigma_{kk},
\label{supp:eq:ssdrf_normalization}
\end{equation}
whenever $c_k>0$.

After each outer iteration we reevaluate the objective in Eq.~\eqref{supp:eq:ssdrf_objective}. We stop when the objective no longer decreases or its relative decrease falls below \(\tau\), and return the last fit accepted before stopping. Algorithm~\ref{algo:ssdr_frobenius} summarizes the complete procedure, and Supplementary Section~\ref{supp:subsec:ssdrf_params} reports the parameter settings.

\subsection{Neural Count Formulation of SSDr (SSDr-NN)}
\label{supp:sec:ssdrnn}

SSDr-NN models each count with a Poisson log-linear model and uses a small neural network to map tissue coordinates to the spot embedding. Let \(X\in\mathbb{N}_0^{n\times p}\) contain the observed UMI counts for \(n\) spots and \(p\) genes, and let \(S\in\mathbb{R}^{n\times d}\) contain the corresponding tissue coordinates. Each coordinate column is min--max normalized to \([0,1]\), giving \(\widetilde S\). A multilayer perceptron \(f_\theta:\mathbb{R}^d\rightarrow\mathbb{R}^r\), with \(L\) ReLU hidden layers of width \(h\) and a linear output layer, maps the normalized coordinates to
\begin{equation}
U_{\mathrm{raw}}
=
f_\theta(\widetilde S)
\in
\mathbb{R}^{n\times r}.
\label{supp:eq:ssdrnn_network}
\end{equation}

The log mean combines a global intercept, learned spot and gene effects, and structured variation across spots and genes. Let \(b_0\in\mathbb{R}\) be the global intercept, and let \(V_{\mathrm{raw}}\in\mathbb{R}^{p\times r}\), \(\alpha_{\mathrm{raw}}\in\mathbb{R}^{n}\), \(\beta_{\mathrm{raw}}\in\mathbb{R}^{p}\), and \(\omega\in\mathbb{R}^{r}\) denote unconstrained model parameters. To make these terms identifiable, we center the spot-level and gene-level parameters:
\begin{equation}
\begin{aligned}
H
&=
I_n-\frac{1}{n}\mathbf{1}_n\mathbf{1}_n^\top,
&
J
&=
I_p-\frac{1}{p}\mathbf{1}_p\mathbf{1}_p^\top,\\
U
&=
HU_{\mathrm{raw}},
&
V
&=
JV_{\mathrm{raw}},\\
\alpha
&=
H\alpha_{\mathrm{raw}},
&
\beta
&=
J\beta_{\mathrm{raw}},\\
\Sigma
&=
\operatorname{diag}
\left\{
\exp(\omega_1),\ldots,\exp(\omega_r)
\right\}.
\end{aligned}
\label{supp:eq:ssdrnn_parameterization}
\end{equation}
These projections center each column of \(U\) across spots and each column of \(V\) across genes, and the exponential keeps the diagonal of \(\Sigma\) positive; \(\alpha\) and \(\beta\) likewise sum to zero:
\[
\mathbf{1}_n^\top\alpha=0,
\qquad
\mathbf{1}_p^\top\beta=0.
\]

These quantities define the linear predictor and Poisson mean:
\begin{equation}
\begin{aligned}
\eta
&=
b_0\mathbf{1}_n\mathbf{1}_p^\top
+
\alpha\mathbf{1}_p^\top
+
\mathbf{1}_n\beta^\top
+
U\Sigma V^\top,\\
\mu
&=
\exp(\eta),\\
X_{ij}
&\sim
\operatorname{Poisson}(\mu_{ij}),
\qquad
i=1,\ldots,n,
\quad
j=1,\ldots,p,
\end{aligned}
\label{supp:eq:ssdrnn_mean}
\end{equation}
where the exponential is applied elementwise. The centering constraints give
\begin{equation}
\frac{1}{p}\eta\mathbf{1}_p
=
b_0\mathbf{1}_n+\alpha,
\qquad
\frac{1}{n}\eta^\top\mathbf{1}_n
=
b_0\mathbf{1}_p+\beta.
\label{supp:eq:ssdrnn_mean_allocation}
\end{equation}

Under this decomposition, \(b_0\) is the overall mean log expression, \(\alpha_i\) absorbs differences in sequencing depth between spots, \(\beta_j\) captures each gene's baseline abundance, and \(U\Sigma V^\top\) carries the spatially structured variation that remains.

After omitting the count-dependent term \(\log(X_{ij}!)\), the average negative log-likelihood is
\begin{equation}
\mathcal{L}_{\mathrm{NLL}}
=
\frac{1}{np}
\sum_{i=1}^{n}
\sum_{j=1}^{p}
\left(
\mu_{ij}
-
X_{ij}\eta_{ij}
\right).
\label{supp:eq:ssdrnn_nll}
\end{equation}

The smoothness term gives greater weight to embedding differences between spatially close spots. Using the normalized coordinates, SSDr-NN constructs
\begin{equation}
\widetilde W_{ij}
=
\begin{cases}
\displaystyle
\exp\left(
-\frac{
\left\lVert
\widetilde S_{i\cdot}
-
\widetilde S_{j\cdot}
\right\rVert_2^2
}{
2\sigma_{\mathrm{nb}}^2
}
\right),
&
i\neq j,\\[8pt]
0,
&
i=j,
\end{cases}
\qquad
W_{ij}
=
\frac{\widetilde W_{ij}}
{\sum_{\ell=1}^{n}\widetilde W_{i\ell}}.
\label{supp:eq:ssdrnn_weights}
\end{equation}
The spatial bandwidth $\sigma_{\mathrm{nb}} > 0$ dictates the distance decay rate of coordinate interactions. Because \(W\) is row-normalized, each spot is pulled toward a weighted average of its neighbors.

The resulting weighted pairwise penalty is
\begin{equation}
\mathcal{P}_{\mathrm{smooth}}(U)
=
\frac{1}{n}
\sum_{i=1}^{n}
\sum_{j=1}^{n}
W_{ij}
\left\lVert
U_{i\cdot}
-
U_{j\cdot}
\right\rVert_2^2.
\label{supp:eq:ssdrnn_smoothness}
\end{equation}
SSDr-NN minimizes
\begin{equation}
\mathcal{F}
=
\mathcal{L}_{\mathrm{NLL}}
+
\lambda_{\mathrm{smooth}}
\mathcal{P}_{\mathrm{smooth}}(U),
\qquad
\lambda_{\mathrm{smooth}}\geq0.
\label{supp:eq:ssdrnn_objective}
\end{equation}
The smoothness weight \(\lambda_{\mathrm{smooth}}\) controls the strength of spatial regularization.

SSDr-NN jointly estimates the coordinate network and the remaining model parameters with full-batch Adam. During training, we keep the current parameters as the best fit whenever the objective improves on the previous best by more than the tolerance. Training stops after \(P\) consecutive epochs without such an improvement or after \(T\) epochs, and returns the retained fit. Algorithm~\ref{algo:ssdr_nn} gives the exact stopping criterion and fitting sequence; Supplementary Section~\ref{supp:subsec:ssdrnn_params} reports the numerical settings.

\subsection{Joint SSDr-F for Multiple Samples}
\label{supp:sec:joint_ssdrf}

Joint SSDr-F extends SSDr-F to several tissue sections measured on the same features. The loading matrix \(V\) is shared across sections while each section keeps its own spatial embedding.

\subsubsection{Shared-Loading Model}
\label{supp:subsec:joint_inputs}

Let \(s=1,\ldots,S\) index the samples. For sample \(s\), let \(Y_s\in\mathbb{R}^{n_s\times p}\) contain numeric input features and let \(C_s\in\mathbb{R}^{n_s\times d}\) contain the corresponding tissue coordinates. For each sample $s$, rows of \(Y_s\) and \(C_s\) refer to the same spots, and column \(j\) of every \(Y_s\) refers to the same feature on a common scale.

For a target rank \(r\), Joint SSDr-F models the feature matrix for sample \(s\) as
\begin{equation}
\begin{aligned}
Y_s
&\approx
\mathbf{1}_{n_s}m_s^\top
+
U_sV^\top,\\
\mathbf{1}_{n_s}^\top U_s
&=
0,
\qquad
V^\top V
=
I_r,
\end{aligned}
\label{supp:eq:joint_mean_spatial_decomposition}
\end{equation}
where \(m_s\in\mathbb{R}^{p}\) is the vector of feature means in sample \(s\), \(U_s\in\mathbb{R}^{n_s\times r}\) is its spatial embedding, and \(V\in\mathbb{R}^{p\times r}\) is the feature loading matrix shared across samples. The constraint \(\mathbf{1}_{n_s}^{\top}U_s=0\) centers each column of \(U_s\) across spots. The orthonormality constraint \(V^\top V=I_r\) fixes the scale of the shared loading directions, so component amplitudes are carried by \(U_s\) without a separate diagonal scale matrix.

The feature-mean vector \(m_s\) and the corresponding centering matrix \(M_s\) are given by
\begin{equation}
m_s
=
\frac{1}{n_s}Y_s^\top\mathbf{1}_{n_s},
\qquad
M_s
:=
I_{n_s}
-
\frac{1}{n_s}
\mathbf{1}_{n_s}\mathbf{1}_{n_s}^\top .
\label{supp:eq:joint_sample_centering}
\end{equation}
The centered feature matrix is then
\begin{equation}
X_s
:=
M_sY_s
=
Y_s-\mathbf{1}_{n_s}m_s^\top,
\qquad
\mathbf{1}_{n_s}^\top X_s=0.
\label{supp:eq:joint_centered_features}
\end{equation}

\subsubsection{Construction of the Joint Objective}
\label{supp:subsec:joint_mean_embedding}

Let \(\widetilde c_{si}\) denote the spatial coordinates of spot \(i\) after applying the same coordinate transformation within each sample.
The transformation used for the DLPFC analysis is given in Eq.~\eqref{supp:eq:joint_dlpfc_coordinates}.
We construct a Gaussian kernel for each sample with a common bandwidth \(\sigma>0\) and center its rows and columns so that \(U_s\) satisfies the centering constraint in Eq.~\eqref{supp:eq:joint_mean_spatial_decomposition}:
\begin{equation}
\begin{aligned}
\widetilde K_{s,ij}
&=
\exp\left(
-\frac{
\left\lVert
\widetilde c_{si}-\widetilde c_{sj}
\right\rVert_2^2
}{
2\sigma^2
}
\right),\\
K_s
&=
M_s\widetilde K_sM_s.
\end{aligned}
\label{supp:eq:joint_centered_kernel}
\end{equation}

The spatial embedding is parameterized as
\begin{equation}
U_s
=
K_sA_s,
\qquad
A_s\in\mathbb{R}^{n_s\times r}.
\label{supp:eq:joint_kernel_embedding}
\end{equation}
Because \(M_s\mathbf{1}_{n_s}=0\), kernel centering implements the zero-mean spatial constraint in Eq.~\eqref{supp:eq:joint_mean_spatial_decomposition}:
\begin{equation}
K_s\mathbf{1}_{n_s}=0,
\qquad
\mathbf{1}_{n_s}^\top K_s=0,
\qquad
\mathbf{1}_{n_s}^\top U_s=0.
\label{supp:eq:joint_embedding_centering}
\end{equation}

With one smoothness weight \(\lambda>0\), Joint SSDr-F minimizes
\begin{equation}
\begin{aligned}
\mathcal{J}(\{A_s\}_{s=1}^S,V)
={}&
\frac{1}{S}\sum_{s=1}^S
\bigg\{
\frac{1}{n_s p}
\left\lVert
X_s-K_sA_sV^\top
\right\rVert_F^2
\\
&\qquad+
\frac{\lambda}{n_s}
\operatorname{tr}(A_s^\top K_sA_s)
\bigg\},
\qquad
V^\top V=I_r.
\end{aligned}
\label{supp:eq:joint_objective}
\end{equation}

The normalization factors $1/(n_s p)$ and $1/n_s$ scale the sample-specific loss terms relative to spot and feature dimensions, while the outer coefficient $1/S$ ensures equal contribution across all tissue sections.

\subsubsection{Solution of the Joint Objective}
\label{supp:subsec:joint_profiled_solution}

We solve Eq.~\eqref{supp:eq:joint_objective} in two stages. First, for a fixed \(V\), we minimize separately over each sample-specific coefficient matrix \(A_s\) and express the fitted embeddings as functions of \(V\). We then substitute these solutions into the joint objective, leaving an optimization problem in \(V\) alone.

For fixed \(V\), the objective separates over samples. Omitting the common factor \(1/S\), the subproblem for sample \(s\) is
\begin{equation}
\mathcal{J}_s(A_s\mid V)
=
\frac{1}{n_s p}
\left\lVert X_s-K_sA_sV^\top\right\rVert_F^2
+
\frac{\lambda}{n_s}
\operatorname{tr}(A_s^\top K_sA_s).
\label{supp:eq:joint_sample_subproblem}
\end{equation}
Using \(V^\top V=I_r\) and differentiating with respect to \(A_s\) gives
\begin{equation}
\nabla_{A_s}\mathcal{J}_s
=
\frac{2}{n_s p}
K_s
\left\{
(K_s+p\lambda I_{n_s})A_s-X_sV
\right\}
=
0.
\label{supp:eq:joint_a_normal_equation}
\end{equation}
Set \(\rho=p\lambda\). Since \(\rho>0\) and \(K_s\) is positive semidefinite, \(K_s+\rho I_{n_s}\) is invertible. One minimizing representative and its fitted embedding are
\begin{equation}
\begin{aligned}
A_s^*
&=
(K_s+\rho I_{n_s})^{-1}X_sV,\\
U_s^*
&=
K_sA_s^*\\
&=
K_s(K_s+\rho I_{n_s})^{-1}X_sV\\
&=
S_sX_sV,
\qquad
S_s
:=
K_s(K_s+\rho I_{n_s})^{-1}.
\end{aligned}
\label{supp:eq:joint_fixed_v_solution}
\end{equation}
Expanding the sample-specific criterion and then substituting Eq.~\eqref{supp:eq:joint_fixed_v_solution} gives
\begin{equation}
\begin{aligned}
n_s p\,\mathcal{J}_s(A_s\mid V)
={}&
\left\lVert X_s-K_sA_sV^\top\right\rVert_F^2
+
\rho\operatorname{tr}(A_s^\top K_sA_s)\\
={}&
\lVert X_s\rVert_F^2
-2\operatorname{tr}(V^\top X_s^\top K_sA_s)\\
&+
\operatorname{tr}\!\left\{
A_s^\top K_s(K_s+\rho I_{n_s})A_s
\right\},\\
n_s p\,\mathcal{J}_s(A_s^*\mid V)
={}&
\lVert X_s\rVert_F^2
-
\operatorname{tr}(V^\top X_s^\top K_sA_s^*)\\
={}&
\lVert X_s\rVert_F^2
-
\operatorname{tr}(V^\top X_s^\top S_sX_sV).
\end{aligned}
\label{supp:eq:joint_profiled_sample}
\end{equation}
Using the identities \((K_s+\rho I_{n_s})A_s^*=X_sV\) and \(K_sA_s^*=S_sX_sV\) gives the profiled sample criterion in Eq.~\eqref{supp:eq:joint_profiled_sample}. The criterion depends on \(V\) only through \(X_s^\top S_sX_s\), which suggests defining the following sample-level and pooled operators in feature space:
\begin{equation}
H_s
:=
\frac{1}{n_s}X_s^\top S_sX_s,
\qquad
H
:=
\frac{1}{S}\sum_{s=1}^S H_s
=
\frac{1}{S}\sum_{s=1}^S
\frac{1}{n_s}
X_s^\top S_sX_s.
\label{supp:eq:joint_pooled_operator}
\end{equation}
Both \(H_s\) and \(H\) are positive semidefinite and act in feature space. For a unit feature direction \(v\),
\begin{equation}
v^\top H_sv
=
\frac{1}{n_s}(X_sv)^\top S_s(X_sv),
\qquad
v^\top Hv
=
\frac{1}{S}\sum_{s=1}^S v^\top H_sv.
\label{supp:eq:joint_direction_target}
\end{equation}
Substituting the sample-specific solutions into the joint objective gives
\begin{equation}
\mathcal{J}(\{A_s^*\}_{s=1}^S,V)
=
\frac{1}{S}\sum_{s=1}^S
\frac{1}{n_s p}\lVert X_s\rVert_F^2
-
\frac{1}{p}
\operatorname{tr}(V^\top HV).
\label{supp:eq:joint_profiled_objective}
\end{equation}
The first term does not depend on \(V\). Hence the shared loading matrix and the corresponding fitted embeddings satisfy
\begin{equation}
\begin{aligned}
\widehat V
&\in
\operatorname*{arg\,max}_{V^\top V=I_r}
\operatorname{tr}(V^\top HV),\\
\widehat U_s
&=
S_sX_s\widehat V,
\qquad
s=1,\ldots,S.
\end{aligned}
\label{supp:eq:joint_profiled_solution}
\end{equation}

To identify the maximizer in Eq.~\eqref{supp:eq:joint_profiled_solution}, write
\(H=Q\Gamma Q^\top\), where \(Q=(q_1,\ldots,q_p)\) is orthogonal and
\(\Gamma=\operatorname{diag}(\gamma_1,\ldots,\gamma_p)\), with
\(\gamma_1\geq\cdots\geq\gamma_p\). For any feasible \(V\), let
\(Z=Q^\top V\), so \(Z^\top Z=I_r\). If
\(w_j=\lVert Z_{j\cdot}\rVert_2^2\), then \(ZZ^\top\) is an orthogonal
projector of rank \(r\), and therefore \(0\leq w_j\leq 1\) and
\(\sum_{j=1}^p w_j=r\). Hence
\[
\operatorname{tr}(V^\top HV)
=
\operatorname{tr}(Z^\top\Gamma Z)
=
\sum_{j=1}^p\gamma_jw_j
\leq
\sum_{j=1}^r\gamma_j.
\]
The upper bound is attained by \(V=Q_r=(q_1,\ldots,q_r)\). We therefore take
\(\widehat V=Q_r\) and obtain \(\widehat U_s\) from
Eq.~\eqref{supp:eq:joint_profiled_solution}.

Forming the full \(n_s\times n_s\) kernel is costly for large sections, so the package can replace each \(K_s\) with a centered Nystr\"om approximation \citep{Williams2001} (Algorithm~\ref{algo:joint_ssdr_f}); the derivation above is otherwise unchanged.

\section{Simulation Studies}\label{app:sim_reproducibility}

We designed two complementary scenarios. Scenario~1 tests recovery of sharp boundaries from heavily overdispersed synthetic counts, and Scenario~2 tests irregular boundaries using real DLPFC expression profiles. Both use a \(50\times 50\) lattice with \(n=2{,}500\) spots, and spot \(i\) has raw coordinates \(z_i=(c_i,r_i)\), where \(c_i,r_i\in\{1,\ldots,50\}\) denote its column and row indices.

\subsection{Scenario 1: Negative binomial simulation with a fixed domain layout}\label{subsec:sim_sharp_generation}

The lattice was divided into seven column-wise domains. For spot \(i\), the domain label was
\[
q_i = 1 + \left\lfloor \frac{7(c_i-1)}{50} \right\rfloor,
\qquad q_i \in \{1,\ldots,7\}.
\]
The simulated expression matrix contained \(p=300\) genes: \(15\) marker genes for each of the seven domains and \(195\) non-marker genes. For each spot and gene, we sampled the count independently from a negative binomial distribution,
\[
X_{ig} \sim \mathrm{NB}(\mu_{ig}, \phi),
\qquad
\mathrm{Var}(X_{ig}) = \mu_{ig} + \frac{\mu_{ig}^2}{\phi},
\]
with size parameter \(\phi=0.5\). For a marker gene \(g\) assigned to domain \(\ell(g)\),
\[
\mu_{ig} =
\begin{cases}
\mu_1, & q_i = \ell(g),\\
\mu_0, & q_i \neq \ell(g),
\end{cases}
\qquad
\mu_0 = 1,\quad \mu_1 = 2.
\]
For non-marker genes, \(\mu_{ig}=\mu_0\) for all spots.

\subsection{Scenario 2: DLPFC expression resampling with variable domain layouts}\label{subsec:sim_bootstrap_generation}

We generated new spatial layouts and assigned each spot a count profile drawn from a fixed pool of annotated human dorsolateral prefrontal cortex (DLPFC) Visium spots \citep{maynard2021transcriptome}. The pool contained \(2{,}500\) spots and \(500\) highly variable genes: \(350\) spots from each of Layer1--Layer6 and \(400\) white matter (WM) spots. The four simulated domains corresponded to
\[
\mathcal{D}=\{\mathrm{Layer1},\mathrm{Layer3},\mathrm{Layer5},\mathrm{WM}\}.
\]

For each simulated dataset, we started with four Voronoi seeds at
\[
(12.5,12.5),\quad (37.5,12.5),\quad (12.5,37.5),\quad (37.5,37.5),
\]
corresponding respectively to Layer1, Layer3, Layer5, and WM. To vary the boundary geometry across replicates, we shifted each seed coordinate by an independent \(\mathrm{Uniform}(-2.5,2.5)\) perturbation. Each spot was assigned to the nearest perturbed seed,
\[
q_i = \arg\min_{a\in\mathcal{D}} \|z_i-s_a\|_2^2.
\]
For each simulated spot with \(q_i=a\), we sampled one reference spot labeled \(a\), with replacement, and used its complete \(500\)-gene count vector.

\subsection{Analysis pipelines and tuning}\label{subsec:sim_pipelines}
We applied PCA, SpatialPCA, BayesSpace, SSDr-F, and SSDr-NN to each simulated dataset and evaluated how well the resulting spot clusters recovered the simulated spatial domains. All methods used the true number of simulated domains: seven in Scenario~1 and four in Scenario~2. We used \(k\)-means for PCA, SSDr-F, and SSDr-NN and Louvain clustering with spatial refinement for SpatialPCA \citep{Shang2022}. For BayesSpace, we followed the MCMC spatial clustering procedure described by \citet{Zhao2021}. Supplementary Table~\ref{tab:supp_sim_pipelines} reports the settings used for each method.

For each method with tuning parameters, we chose the setting with the highest mean ARI on 40 pilot datasets per scenario and fixed it for the 200 evaluation datasets, which were generated independently of the pilot data.

\section{Evaluation Metrics}\label{app:metrics}

We use metrics that capture complementary aspects of performance. The Adjusted Rand Index (ARI) measures agreement with the reference labels, whereas the spatial chaos score (CHAOS) and the Percentage of Abnormal Spots (PAS) measure the spatial coherence of the clusters. Moran's \(I\) evaluates spatial autocorrelation in the embeddings.

\paragraph{Adjusted Rand Index (ARI; higher is better).}
Let $\{U_1,\dots,U_R\}$ be the reference partition and $\{V_1,\dots,V_C\}$ the predicted one. With $n_{ij}=|U_i\cap V_j|$, $a_i=\sum_j n_{ij}$, $b_j=\sum_i n_{ij}$, and $n=\sum_{ij} n_{ij}$, the adjusted Rand index of \citet{Hubert1985} is
\[
\mathrm{ARI}=\frac{\sum_{ij}\binom{n_{ij}}{2}-\Big[\sum_i\binom{a_i}{2}\sum_j\binom{b_j}{2}\Big]/\binom{n}{2}}{\tfrac12\Big[\sum_i\binom{a_i}{2}+\sum_j\binom{b_j}{2}\Big]-\Big[\sum_i\binom{a_i}{2}\sum_j\binom{b_j}{2}\Big]/\binom{n}{2}},
\]
ARI equals \(1\) for identical partitions and has expected value \(0\) under random partitioning with fixed cluster sizes.

\paragraph{Spatial CHAOS score (lower is better).}
We calculate CHAOS using the definition implemented in SpatialPCA \citep{Shang2022}. Let \(\mathbf{z}_i=(z_{i1},z_{i2})^\top\) denote the spatial coordinates of spot \(i\), and let \(\widehat c_i\) denote its inferred cluster label. Each coordinate dimension is standardized across the \(N\) spots:
\[
\widetilde z_{id}
=
\frac{z_{id}-\overline z_d}{s_d},
\qquad
\overline z_d
=
\frac{1}{N}\sum_{i=1}^{N}z_{id},
\qquad
s_d^2
=
\frac{1}{N-1}\sum_{i=1}^{N}
\left(z_{id}-\overline z_d\right)^2,
\quad d\in\{1,2\}.
\]
For an inferred cluster \(g\), define \(\mathcal{C}_g=\{i:\widehat c_i=g\}\). The contribution of spot \(i\) is
\[
d_i
=
\begin{cases}
\displaystyle
\min_{j\in\mathcal{C}_{\widehat c_i}\setminus\{i\}}
\left\|
\widetilde{\mathbf{z}}_i
-
\widetilde{\mathbf{z}}_j
\right\|_2,
&
\left|\mathcal{C}_{\widehat c_i}\right|\geq 2,
\\[6pt]
0,
&
\left|\mathcal{C}_{\widehat c_i}\right|=1.
\end{cases}
\]
The CHAOS score is
\[
\mathrm{CHAOS}
=
\frac{1}{N}\sum_{i=1}^{N}d_i.
\]

\paragraph{Percentage of Abnormal Spots (PAS; lower is better).}
Following \citet{Shang2022}, let \(\mathcal{N}_{10}(i)\) denote the ten nearest spots to \(i\), measured from the original spatial coordinates and excluding \(i\). A spot is classified as abnormal when at least six of these neighbours have a different inferred label:
\[
\mathrm{PAS}
=
\frac{100}{N}
\sum_{i=1}^{N}
\mathbb{I}
\left\{
\sum_{j\in\mathcal{N}_{10}(i)}
\mathbb{I}
\left(
\widehat c_j
\neq
\widehat c_i
\right)
\geq 6
\right\}.
\]

\paragraph{Moran's \(I\).}
For each method, we calculated global Moran's \(I\) \citep{Moran1950} separately for the first five embedding columns. Let \(e_\ell\in\mathbb{R}^{n}\) denote component \(\ell\), and define its centred values as
\[
z_\ell
=
e_\ell
-
\frac{\mathbf{1}_n^\top e_\ell}{n}\mathbf{1}_n .
\]
Matching the hexagonal Visium layout, we connected each spot to its six nearest neighbors, symmetrized the edge set, and row-standardized the resulting matrix. The row sums are therefore one and \(\sum_{i,j}w_{ij}=n\). For column \(\ell\), Moran's \(I\) is
\[
I_\ell
=
\frac{z_\ell^\top Wz_\ell}{z_\ell^\top z_\ell},
\qquad
\ell=1,\ldots,5.
\]
Mean Moran's \(I\) was calculated as the arithmetic mean of \(I_1,\ldots,I_5\) for each embedding (Supplementary Table~\ref{tab:supp_dlpfc_fixed_metrics}); component-wise values for section 151673 are given in Supplementary Table~\ref{tab:supp_moran_components_151673}.

\paragraph{Simulation summaries.}
Mean ARI, CHAOS and PAS are reported with 95\% percentile bootstrap confidence intervals (Supplementary Table~\ref{tab:supp_sim_results}). For each scenario, we resampled the 200 evaluation datasets with replacement 2,000 times, using the same resamples across methods.

\clearpage
\section{Algorithms}\label{app:pseudocode}

\begin{algorithm}[H]
\caption{Detailed SSDr-F fitting procedure}
\label{algo:ssdr_frobenius}
\begin{algorithmic}[1]

\Require
    input matrix $\mathbf{X} \in \mathbb{R}^{n \times p}$,
    spatial coordinates $\mathbf{S} \in \mathbb{R}^{n \times d}$,
    rank $r$,
    kernel bandwidth $\sigma$,
    smoothness weight $\lambda$,
    maximum iterations $T$,
    tolerance $\tau$,
    optional double-centering flag $c$.
\Ensure
    fitted embedding $\mathbf{U}$, loadings $\mathbf{V}$, scale matrix $\boldsymbol{\Sigma}$, best objective value, and mean squared reconstruction error.

\State Apply global min--max rescaling to the coordinates and construct the Gaussian kernel $\mathbf{K}$.
\If{$c$ is true}
    \State Replace $\mathbf{X}$ and $\mathbf{K}$ by the double-centered matrices in Eq.~\eqref{supp:eq:ssdrf_centering}.
\EndIf
\State Compute the rank-$r$ SVD of $\mathbf{X}$ and initialize $\mathbf{V}$ and $\boldsymbol{\Sigma}$ from the SVD.
\State Set $L_{\mathrm{best}}\leftarrow\infty$.

\For{$t = 1,\ldots,T$}
    \State Set $\mathbf{A}\leftarrow\mathbf{0}$ and $\mathbf{R}_1\leftarrow\mathbf{X}$.
    \For{$k=1,\ldots,r$}
        \State Set $d_k\leftarrow\boldsymbol{\Sigma}_{kk}$ and $\mathbf{v}_k\leftarrow\mathbf{V}_{\cdot k}$.
        \State Solve for $\mathbf{a}_k$:
        \Statex \hspace{\algorithmicindent}$
        \left(d_k\mathbf{K}+\lambda p\,d_k^{-1}\mathbf{I}_n\right)\mathbf{a}_k
        =\mathbf{R}_k\mathbf{v}_k.$
        \State Set $\mathbf{A}_{\cdot k}\leftarrow\mathbf{a}_k$ and
        \Statex \hspace{\algorithmicindent}$
        \mathbf{R}_{k+1}\leftarrow
        \mathbf{R}_k-(\mathbf{K}\mathbf{a}_k)(d_k\mathbf{v}_k^\top).$
    \EndFor
    \State Set $\mathbf{U}\leftarrow \mathbf{K}\mathbf{A}$.
    \State Set $\mathbf{Z}\leftarrow\mathbf{K}\mathbf{A}\boldsymbol{\Sigma}$, $\mathbf{M}\leftarrow\mathbf{Z}^\top\mathbf{Z}$, and $\mathbf{B}\leftarrow\mathbf{X}^\top\mathbf{Z}$.
    \State Solve $\mathbf{V}\mathbf{M}=\mathbf{B}$ for $\mathbf{V}$.
    \For{$k=1,\ldots,r$}
        \State Set $c_k\leftarrow\lVert\mathbf{V}_{\cdot k}\rVert_2$.
        \If{$c_k>0$}
            \State $\mathbf{V}_{\cdot k}\leftarrow\mathbf{V}_{\cdot k}/c_k$ and $\boldsymbol{\Sigma}_{kk}\leftarrow c_k\boldsymbol{\Sigma}_{kk}$.
        \EndIf
    \EndFor
    \State Evaluate $L_{\mathrm{new}}\leftarrow\mathcal{L}(A,\Sigma,V)$ using Eq.~\eqref{supp:eq:ssdrf_objective}.
    \If{$L_{\mathrm{new}}\geq L_{\mathrm{best}}$}
        \State \textbf{break}
    \EndIf
    \If{$L_{\mathrm{best}}<\infty$ \textbf{and} $(L_{\mathrm{best}}-L_{\mathrm{new}})/|L_{\mathrm{best}}|<\tau$}
        \State \textbf{break}
    \EndIf
    \State Store the current $\mathbf{U}$, $\mathbf{V}$, and $\boldsymbol{\Sigma}$ as the best state.
    \State Set $L_{\mathrm{best}}\leftarrow L_{\mathrm{new}}$.
\EndFor

\State Restore the best stored $\mathbf{U}$, $\mathbf{V}$, and $\boldsymbol{\Sigma}$.
\State Compute $E_{\mathrm{rec}}\leftarrow\lVert\mathbf{X}-\mathbf{U}\boldsymbol{\Sigma}\mathbf{V}^\top\rVert_F^2/(np)$ for the best state.
\State \Return the best stored $\mathbf{U}$, $\mathbf{V}$, $\boldsymbol{\Sigma}$, $L_{\mathrm{best}}$, and $E_{\mathrm{rec}}$.
\end{algorithmic}
\end{algorithm}

\begin{algorithm}[H]
\caption{SSDr-NN fitting procedure}
\label{algo:ssdr_nn}
\begin{algorithmic}[1]

\Require
    count matrix $\mathbf{X} \in \mathbb{N}_0^{n \times p}$,
    spatial coordinates $\mathbf{S} \in \mathbb{R}^{n \times d}$,
    rank $r$,
    neural-network width $h$ and depth $L$,
    smoothness weight $\lambda_{\mathrm{smooth}}$,
    spatial-weight bandwidth $\sigma_{\mathrm{nb}}$,
    Adam learning rate,
    maximum epochs $T$,
    patience $P$,
    improvement threshold $\tau$.
\Ensure
    fitted spot embedding $\mathbf{U}$, feature loadings $\mathbf{V}$,
    positive component scales $(\Sigma_{11},\ldots,\Sigma_{rr})$,
    and retained objective value $\mathcal{F}_{\mathrm{best}}$.

\State Normalize each coordinate column of $\mathbf{S}$ to obtain $\widetilde{\mathbf{S}}$.
\State Construct $\mathbf{W}$ using Eq.~\eqref{supp:eq:ssdrnn_weights}.
\State Initialize $f_\theta$, $\mathbf{V}_{\mathrm{raw}}$, $\boldsymbol{\omega}$, $b_0$, $\boldsymbol{\alpha}_{\mathrm{raw}}$, and $\boldsymbol{\beta}_{\mathrm{raw}}$.
\State Set $\mathcal{F}_{\mathrm{best}}\leftarrow\infty$, clear the checkpoint, and set $c\leftarrow0$.

\For{$t = 1,\ldots,T$}
    \State Compute the model quantities in Eqs.~\eqref{supp:eq:ssdrnn_parameterization} and~\eqref{supp:eq:ssdrnn_mean}.
    \State Evaluate $\mathcal{F}_t$ and retain $\mathbf{U}$, $\mathbf{V}$, and the component scales from this pre-update evaluation.
    \State Compute the gradients of $\mathcal{F}_t$ and apply one Adam update.
    \If{$\mathcal{F}_t$ is finite \textbf{and} (the checkpoint is empty \textbf{or} $\mathcal{F}_t<\mathcal{F}_{\mathrm{best}}-\tau(1+|\mathcal{F}_{\mathrm{best}}|)$)}
        \State Store the retained fitted quantities as the checkpoint.
        \State Set $\mathcal{F}_{\mathrm{best}}\leftarrow\mathcal{F}_t$ and $c\leftarrow0$.
    \Else
        \State Set $c\leftarrow c+1$.
    \EndIf
    \If{$c\geq P$}
        \State \textbf{break}
    \EndIf
\EndFor

\If{the checkpoint is empty}
    \State Terminate with an error because no finite objective was obtained.
\EndIf
\State Retrieve the fitted quantities stored in the checkpoint.
\State Apply the deterministic sign convention to paired columns of $\mathbf{U}$ and $\mathbf{V}$.
\State \Return the checkpointed $\mathbf{U}$, $\mathbf{V}$,
component scales $(\Sigma_{11},\ldots,\Sigma_{rr})$,
and $\mathcal{F}_{\mathrm{best}}$.
\end{algorithmic}
\end{algorithm}

\begin{algorithm}[H]
\caption{Joint SSDr-F fitting procedure}
\label{algo:joint_ssdr_f}
\begin{algorithmic}[1]

\Require
    feature-aligned matrices \(\{Y_s\in\mathbb{R}^{n_s\times p}\}_{s=1}^S\),
    matched spatial coordinates \(\{C_s\}_{s=1}^S\),
    and rank \(r\).
\Statex \hspace{\algorithmicindent}
    Common kernel bandwidth \(\sigma\), smoothness weight \(\lambda\),
    and an exact dense or Nystr\"om kernel solver.
\Ensure
    sample means \(\{\widehat m_s\}_{s=1}^S\),
    sample-specific embeddings \(\{\widehat U_s\}_{s=1}^S\).
\Statex \hspace{\algorithmicindent}
    Shared loading matrix \(\widehat V\).

\State Set \(\rho\leftarrow p\lambda\) and use one kernel solver for all samples.
\For{\(s=1,\ldots,S\)}
    \State Set \(\widehat m_s\leftarrow n_s^{-1}Y_s^\top\mathbf{1}_{n_s}\) and \(X_s\leftarrow Y_s-\mathbf{1}_{n_s}\widehat m_s^\top\).
    \State Apply the within-sample coordinate transformation to \(C_s\).
    \State Construct and center the selected Gaussian-kernel representation using \(\sigma\).
    \State Evaluate \(\widetilde X_s\leftarrow S_sX_s\) and set \(H_s\leftarrow n_s^{-1}X_s^\top\widetilde X_s\).
\EndFor
\State Set \(H\leftarrow S^{-1}\sum_{s=1}^S H_s\).
\State Let \(\widehat V\) contain the leading \(r\) orthonormal eigenvectors of \(H\).
\For{\(s=1,\ldots,S\)}
    \State Set \(\widehat U_s\leftarrow\widetilde X_s\widehat V\).
\EndFor
\State \Return \(\{\widehat m_s,\widehat U_s\}_{s=1}^S\) and \(\widehat V\).
\end{algorithmic}
\end{algorithm}

\section{Parameter Settings and Implementation Details}\label{app:params}

\subsection{Data Preprocessing}\label{subsec:preprocessing}

\paragraph{Single-section DLPFC analyses.}
The reported single-section DLPFC SSDr-F analysis used the top \(2{,}000\) highly variable genes (HVGs), \texttt{Seurat} log-normalization with scale factor \(10{,}000\), \texttt{ScaleData}, and the top \(15\) principal components. The DLPFC SSDr-NN fits used raw UMI counts for \(1{,}000\) HVGs selected within each section, without log-normalization or PCA.

\subsubsection{Joint SSDr-F Analysis of the DLPFC Sections}
\label{supp:subsec:joint_dlpfc_preprocessing}

\paragraph{Sample and feature processing.}
The joint analysis included all \(47{,}681\) spots within the tissue from the \(12\) DLPFC sections, including \(352\) spots without manual layer labels. All count matrices contained the same \(G_0=33{,}538\) genes in the same order, identified by unique Ensembl IDs. Let \(N_{sig}\) denote the raw count for gene \(g\) at spot \(i\) in sample \(s\). The library size was calculated over this full gene set before feature selection, and each count was transformed as
\begin{equation}
\ell_{si}
=
\sum_{g=1}^{G_0}N_{sig},
\qquad
Z_{sig}
=
\log\left(
1+
\frac{10^4N_{sig}}{\ell_{si}}
\right).
\label{supp:eq:joint_dlpfc_normalization}
\end{equation}
All retained spots satisfied \(\ell_{si}>0\).

Within each section, genes were ranked by standardized variance using variance-stabilizing transformation. These ranks were converted to percentile scores and averaged across samples to select the top 2,000 consensus highly variable genes.

\paragraph{Common-PCA input construction.}
Let \(G_s\in\mathbb{R}^{n_s\times G}\) denote the resulting spot-by-gene log-normalized matrix for the \(G=2{,}000\) selected genes. Define the retained-gene mean by
\begin{equation}
\mu_s
=
\frac{1}{n_s}G_s^\top\mathbf{1}_{n_s}.
\label{supp:eq:joint_gene_mean}
\end{equation}
Each section was treated as one analysis unit when constructing the common feature basis. Using the centering matrix \(M_s\) in Eq.~\eqref{supp:eq:joint_sample_centering}, the pooled feature scales were
\begin{equation}
d_g^2
=
\frac{1}{S}\sum_{s=1}^S
\frac{
\left\lVert M_sG_{s,\cdot g}\right\rVert_2^2
}{
n_s-1
},
\qquad
D
=
\operatorname{diag}(d_1,\ldots,d_G).
\label{supp:eq:joint_common_scale}
\end{equation}
The retained genes satisfied \(d_g>10^{-10}\max_h d_h\), and the same matrix \(D\) was applied to all samples.

The common PCA loading matrix is obtained from the pooled within-sample covariance
\begin{equation}
C_{\mathrm{PCA}}
=
\frac{1}{S}\sum_{s=1}^S
\frac{1}{n_s-1}
\left(M_sG_sD^{-1}\right)^\top
\left(M_sG_sD^{-1}\right).
\label{supp:eq:joint_common_pca}
\end{equation}
Let \(L\in\mathbb{R}^{G\times p}\) contain the leading \(p\) orthonormal eigenvectors of \(C_{\mathrm{PCA}}\). Applying \(L\) to every sample gives
\begin{equation}
\begin{aligned}
Y_s
&=
G_sD^{-1}L,\\
m_s
&=
\frac{1}{n_s}Y_s^\top\mathbf{1}_{n_s}
=
L^\top D^{-1}\mu_s,\\
M_sY_s
&=
M_sG_sD^{-1}L.
\end{aligned}
\label{supp:eq:joint_common_scores}
\end{equation}
The covariance in Eq.~\eqref{supp:eq:joint_common_pca} uses within-sample deviations, while \(Y_s\) retains the projected sample mean. Joint SSDr-F was fitted to \(p=15\) common-PC scores in the DLPFC analysis. The same equal-section averaging rule is used here and in the Joint criterion in Eq.~\eqref{supp:eq:joint_objective}.

\paragraph{Spatial coordinates.}
The spatial inputs were the full-resolution pixel coordinates, with pixel column as the horizontal coordinate and pixel row as the vertical coordinate. Let \(\overline c_s=n_s^{-1}\sum_{i=1}^{n_s}c_{si}\) denote the coordinate centroid. Within each section, the coordinates were centered and divided isotropically by their largest axis range,
\begin{equation}
\widetilde c_{si}
=
\frac{c_{si}-\overline c_s}{a_s},
\qquad
a_s
=
\max_{q=1,\ldots,d}
\left\{
\max_i c_{siq}-\min_i c_{siq}
\right\}.
\label{supp:eq:joint_dlpfc_coordinates}
\end{equation}
This rescaling allows a common kernel bandwidth to be used across tissue sections of different sizes.

\subsection{Hyperparameter Specification}\label{subsec:params}

\subsubsection{SSDr-F}\label{supp:subsec:ssdrf_params}
SSDr-F has three hyperparameters: the embedding rank \(r\), Gaussian kernel bandwidth \(\sigma\), and smoothness weight \(\lambda\). If \(\lambda\) is not supplied, the package uses a data-dependent default. Let \(s_r\) denote the \(r\)th singular value, equivalently the smallest retained singular value, of the matrix used for fitting, and let \(K\) denote the corresponding kernel. The default is
\[
\lambda_{\mathrm{default}}
= \frac{0.1}{0.9}\,\frac{s_r^2}{np}\,\mathrm{tr}(K).
\]
At SVD initialization, the \(k\)th coefficient update contains \(s_kK+(\lambda p/s_k)I_n\), where \(s_k\) is the corresponding retained singular value. Using \(\bar\kappa=\operatorname{tr}(K)/n\) as a scalar reference for the kernel scale gives
\[
\frac{\lambda_{\mathrm{default}}p/s_k}{s_k\bar\kappa}
=
\frac{0.1}{0.9}\left(\frac{s_r}{s_k}\right)^2.
\]

Tying \(\lambda\) to \(s_r\) gives the weakest retained component a modest amount of smoothing, while stronger components, with larger \(s_k\), are smoothed proportionally less.

The reported SSDr-F simulation analyses and DLPFC section comparison used this default rule. In the DLPFC analysis, rank was fixed at five and the Gaussian bandwidth at \(0.15\) for all 12 sections; the realized value of \(\lambda_{\mathrm{default}}\) was therefore determined separately from each section's input matrix. The alternating fitting procedure used at most \(100\) outer iterations and a relative tolerance of \(10^{-2}\).

\paragraph{Optional double-centering.}
SSDr-F can fit either the supplied feature matrix and Gaussian kernel or their doubly centered counterparts. When \texttt{center = TRUE}, the centered matrices are
\begin{equation}
X_c=HXJ,
\qquad
K_c=HKH,
\qquad
H=I_n-\frac{1}{n}\mathbf{1}_n\mathbf{1}_n^\top,
\quad
J=I_p-\frac{1}{p}\mathbf{1}_p\mathbf{1}_p^\top.
\label{supp:eq:ssdrf_centering}
\end{equation}
The matrices \(X_c\) and \(K_c\) then replace \(X\) and \(K\) before SVD initialization, calculation of the data-dependent default \(\lambda\), and model fitting. This transformation removes row and column means from the feature matrix and centers the kernel across spots; consequently, each column of \(K_cA\) has zero mean across spots. The reported single-sample SSDr-F analyses used the supplied feature matrices and uncentered Gaussian kernels directly (\texttt{center = FALSE}).

\subsubsection{SSDr-NN}\label{supp:subsec:ssdrnn_params}

Supplementary Table~\ref{tab:supp_sim_pipelines} lists the SSDr-NN settings used in the simulations. For the DLPFC analysis, all 12 sections used \(1{,}000\) highly variable genes, rank \(r=5\), \(\sigma_{\mathrm{nb}}=0.05\), \(\lambda_{\mathrm{smooth}}=0.01\), two hidden layers of width 64 with ReLU activation, and an Adam learning rate of \(0.01\). Training used at most \(2{,}000\) epochs, patience 50, and improvement threshold \(10^{-5}\). Because the SSDr-NN objective is non-convex, we fitted each section from three random initializations and kept the fit with the lowest penalized objective.

\subsubsection{Joint SSDr-F}\label{supp:subsec:joint_params}
The reported DLPFC fit used rank \(r=5\), common bandwidth \(\sigma=0.10\), and common smoothness weight \(\lambda=1\). With \(p=15\) common-PC features, the ridge parameter was \(\rho=p\lambda=15\). The model retained the sample-specific feature means, centered each spatial kernel, and used the Nystr\"om solver with \(200\) landmarks per sample. Spectral truncation used a relative tolerance of \(10^{-10}\). Algorithm~\ref{algo:joint_ssdr_f} summarizes the fitting procedure.

\subsection{Clustering and visualization of DLPFC embeddings}\label{subsec:baselines}

To assess laminar organization, we fitted Gaussian mixture models to the original PCA, SSDr-F, SSDr-NN and SpatialPCA embeddings. The EEE model in \texttt{mclust} \citep{Scrucca2016} uses a full covariance matrix shared across clusters, allowing correlations among embedding dimensions. The number of clusters matched the available reference categories: five for sections 151669--151672 and seven for the remaining sections.

\begin{itemize}
    \item \textbf{PCA:} counts were log-normalized to a library size of \(10{,}000\); the top \(2{,}000\) variable genes were scaled, and \texttt{Seurat::RunPCA} produced \(15\) principal-component scores.
    \item \textbf{SpatialPCA:} the \texttt{SpatialPCA} R package \citep{Shang2022} used \(3{,}000\) spatially variable genes, \(20\) spatial components, and a package-selected kernel bandwidth.
\end{itemize}

In section 151510, we excluded one spot because it was missing from the SpatialPCA embedding.

\paragraph{UMAP display for section 151673.}
For display only, the SSDr-F, SSDr-NN and SpatialPCA projections were aligned to the PCA projection by Procrustes alignment over spots.

\section{Supplementary Tables}

\begin{table}[H]
\centering
\caption{Spatial domain recovery across 200 evaluation datasets per scenario. Entries are means with 95\% bootstrap confidence intervals.}
\label{tab:supp_sim_results}
\footnotesize
\setlength{\tabcolsep}{0.5pt}
\begin{tabular}{@{}clccc@{}}
\toprule
Scen. & Method & ARI & CHAOS & PAS (\%) \\
\midrule
\multirow{5}{*}{1}
& PCA        & \shortstack{0.0100\\{\scriptsize (0.00961--0.0104)}} & \shortstack{0.103\\{\scriptsize (0.1029--0.1031)}} & \shortstack{98.6\\{\scriptsize (98.6--98.7)}} \\
& SpatialPCA & \shortstack{0.939\\{\scriptsize (0.938--0.941)}} & \shortstack{0.0701\\{\scriptsize (0.0700--0.0702)}} & \shortstack{1.76\\{\scriptsize (1.71--1.81)}} \\
& BayesSpace & \shortstack{0.731\\{\scriptsize (0.715--0.747)}} & \shortstack{0.0721\\{\scriptsize (0.0719--0.0723)}} & \shortstack{3.65\\{\scriptsize (3.49--3.81)}} \\
& SSDr-F     & \shortstack{0.777\\{\scriptsize (0.769--0.785)}} & \shortstack{0.0699\\{\scriptsize (0.0698--0.0700)}} & \shortstack{2.82\\{\scriptsize (2.69--2.95)}} \\
& SSDr-NN    & \shortstack{0.942\\{\scriptsize (0.938--0.945)}} & \shortstack{0.0693\\{\scriptsize (0.0693--0.0694)}} & \shortstack{0.406\\{\scriptsize (0.384--0.429)}} \\
\midrule
\multirow{5}{*}{2}
& PCA        & \shortstack{0.456\\{\scriptsize (0.454--0.458)}} & \shortstack{0.0767\\{\scriptsize (0.0766--0.0768)}} & \shortstack{21.0\\{\scriptsize (20.7--21.2)}} \\
& SpatialPCA & \shortstack{0.989\\{\scriptsize (0.988--0.990)}} & \shortstack{0.0695\\{\scriptsize (0.06945--0.06953)}} & \shortstack{0.560\\{\scriptsize (0.532--0.590)}} \\
& BayesSpace & \shortstack{0.970\\{\scriptsize (0.962--0.977)}} & \shortstack{0.0701\\{\scriptsize (0.0700--0.0702)}} & \shortstack{1.04\\{\scriptsize (0.958--1.13)}} \\
& SSDr-F     & \shortstack{0.945\\{\scriptsize (0.943--0.946)}} & \shortstack{0.0694\\{\scriptsize (0.0694--0.0695)}} & \shortstack{1.68\\{\scriptsize (1.63--1.72)}} \\
& SSDr-NN    & \shortstack{0.990\\{\scriptsize (0.989--0.991)}} & \shortstack{0.0693\\{\scriptsize (0.06929--0.06931)}} & \shortstack{0.239\\{\scriptsize (0.224--0.253)}} \\
\bottomrule
\end{tabular}
\end{table}

\begin{table}[H]
\centering
\caption{Method-specific analysis settings for the single-sample simulation study.}
\label{tab:supp_sim_pipelines}
\footnotesize
\setlength{\tabcolsep}{4pt}
\renewcommand{\arraystretch}{1.15}
\begin{tabular}{>{\raggedright\arraybackslash}p{0.13\textwidth} >{\raggedright\arraybackslash}p{0.36\textwidth} >{\raggedright\arraybackslash}p{0.43\textwidth}}
\toprule
Method & Input and preprocessing & Method fitting and clustering \\
\midrule
PCA & Seurat-equivalent normalization and scaling with \texttt{scale.factor = 10000} and \texttt{scale.max = 10}. & Exact \(15\)-component PCA followed by \(k\)-means with \texttt{nstart = 20} and \texttt{iter.max = 100}. \\
\addlinespace
SpatialPCA \citep{Shang2022} & \texttt{CreateSpatialPCAObject(gene.type = "custom")}. & \texttt{kerneltype = "gaussian"}; \texttt{bandwidthtype = "SJ"} (Sheather--Jones); \texttt{sparseKernel = FALSE}; \texttt{fast = FALSE}; \texttt{SpatialPCnum = 20}; \texttt{maxiter = 300}; Louvain clustering with \texttt{knearest = 50}, followed by \texttt{refine\_cluster\_10x(shape = "square")}. \\
\addlinespace
BayesSpace \citep{Zhao2021} & \texttt{spatialPreprocess(platform = "ST", n.HVGs = min(2000, p), n.PCs = 15, log.normalize = TRUE, skip.PCA = FALSE)}. & \texttt{spatialCluster(use.dimred = "PCA", d = 7, init.method = "mclust", model = "t", precision = "equal", gamma = 3, beta = 0.01, nrep = 10000, burn.in = 1000, thin = 100)}; posterior-modal \texttt{spatial.cluster} labels. \\
\addlinespace
SSDr-F, Scenario~1 & Normalization to the dataset median library size; \(\log(1+x)\); gene-wise centering and sample-SD scaling; exact \(15\)-component PCA. & \texttt{rank = 7}; \texttt{bandwidth = 0.15}; \texttt{lambda = NULL}; \texttt{center = FALSE}; \texttt{max\_iter = 100}; \texttt{tol = 0.01}; \(k\)-means with \texttt{nstart = 20} and \texttt{iter.max = 100}. \\
SSDr-F, Scenario~2 & Normalization to a library size of \(10{,}000\); \(\log(1+x)\); gene-wise centering and sample-SD scaling; scaled values capped at \(10\); exact \(15\)-component PCA. & \texttt{rank = 7}; \texttt{bandwidth = 0.10}; \texttt{lambda = NULL}; \texttt{center = FALSE}; \texttt{max\_iter = 100}; \texttt{tol = 0.01}; \(k\)-means with \texttt{nstart = 20} and \texttt{iter.max = 100}. \\
\addlinespace
SSDr-NN & No normalization or PCA preprocessing. & Rank \(5\), two hidden layers, learning rate \(0.005\), patience \(50\), and tolerance \(10^{-5}\). Scenario~1 used \(\lambda_{\mathrm{smooth}}=0.005\), \(\sigma_{\mathrm{nb}}=0.10\), width \(128\), and at most \(500\) epochs; Scenario~2 used \(0.03\), \(0.20\), width \(64\), and at most \(1{,}200\) epochs. \(k\)-means with \texttt{nstart = 20} and \texttt{iter.max = 100}. \\
\bottomrule
\end{tabular}
\end{table}

\begin{table}[H]
\centering
\caption{DLPFC embedding and clustering metrics, reported as means (standard deviations) across 12 sections. ARI, PAS and CHAOS were calculated from GMM-EEE labels. For each section, the Moran's \(I\) summary is the arithmetic mean of the values for the first five embedding columns.}
\label{tab:supp_dlpfc_fixed_metrics}
\begin{tabular}{lcccc}
\toprule
Method & Moran's \(I\) & ARI & PAS (\%) & CHAOS \\
\midrule
PCA        & 0.603 (0.053) & 0.385 (0.106) & 24.301 (6.358) & 0.0655 (0.0032) \\
SSDr-F     & 0.989 (0.002) & 0.431 (0.119) & 1.475 (0.352)  & 0.0584 (0.0029) \\
SSDr-NN    & 0.988 (0.020) & 0.364 (0.149) & 1.198 (0.473)  & 0.0583 (0.0028) \\
SpatialPCA & 0.960 (0.010) & 0.446 (0.100) & 2.519 (0.903)  & 0.0588 (0.0032) \\
\bottomrule
\end{tabular}
\end{table}

\begin{table}[H]
\centering
\caption{Component-wise Moran's \(I\) for the first five embedding columns in DLPFC section 151673.}
\label{tab:supp_moran_components_151673}
\setlength{\tabcolsep}{4pt}
\begin{tabular}{lrrrrrr}
\toprule
Method & Column 1 & Column 2 & Column 3 & Column 4 & Column 5 & Mean \\
\midrule
PCA        & 0.908 & 0.551 & 0.797 & 0.583 & 0.496 & 0.667 \\
SSDr-F     & 0.995 & 0.982 & 0.991 & 0.985 & 0.986 & 0.988 \\
SSDr-NN    & 0.991 & 0.992 & 0.995 & 0.993 & 0.996 & 0.993 \\
SpatialPCA & 0.990 & 0.972 & 0.941 & 0.883 & 0.930 & 0.943 \\
\bottomrule
\end{tabular}
\end{table}

\clearpage

\section{Supplementary Figures}
\label{supp:sec:figures}
\captionsetup[figure]{labelformat=suppfig,labelsep=colon,font=small}

\begin{figure}[H]
\centering
\includegraphics[page=1,width=\linewidth,height=0.84\textheight,keepaspectratio]{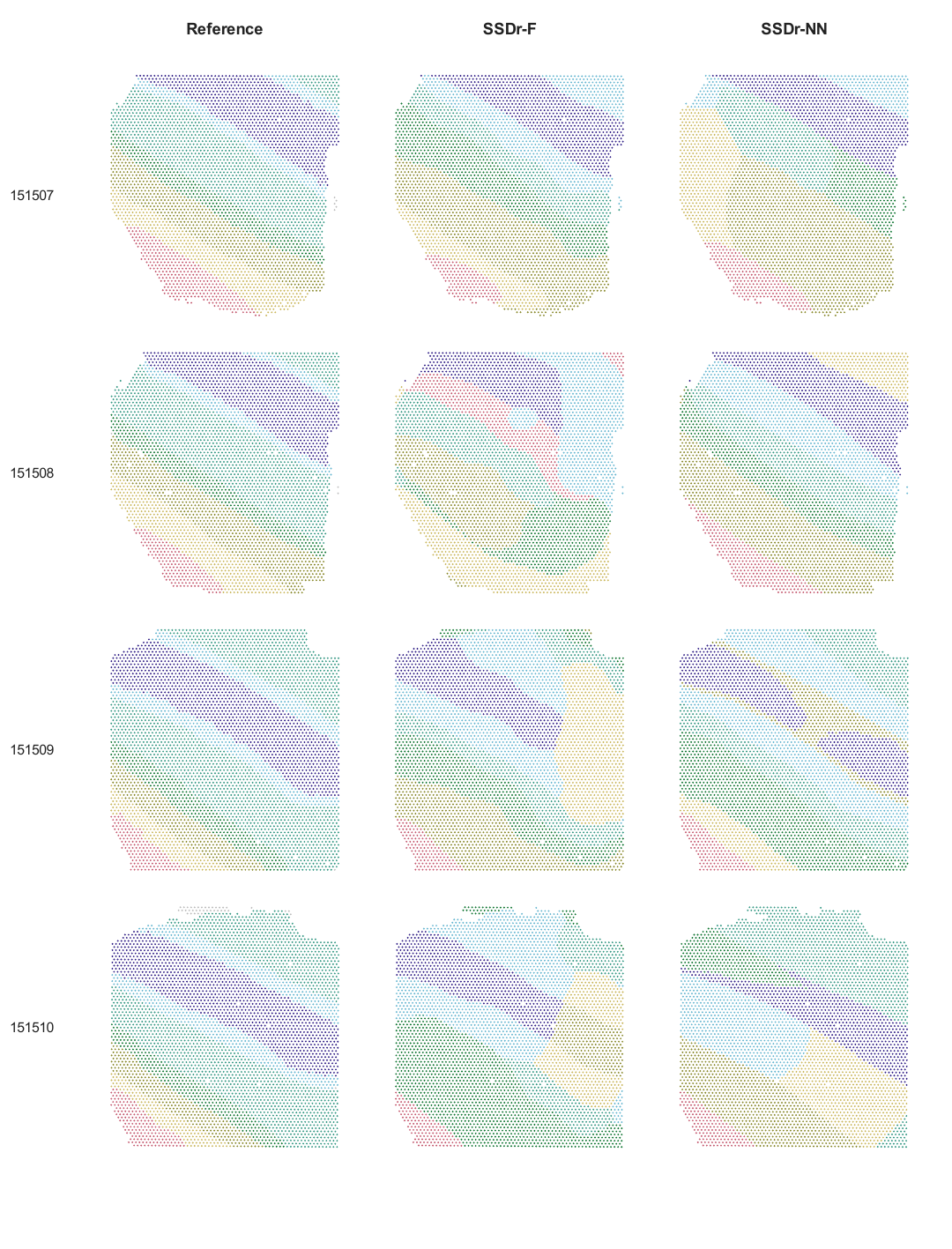}
\caption{SSDr-F and SSDr-NN clustering results in DLPFC sections 151507--151510.}
\label{fig:supp_dlpfc_all12_g1}
\end{figure}

\clearpage

\begin{figure}[H]
\centering
\includegraphics[page=2,width=\linewidth,height=0.84\textheight,keepaspectratio]{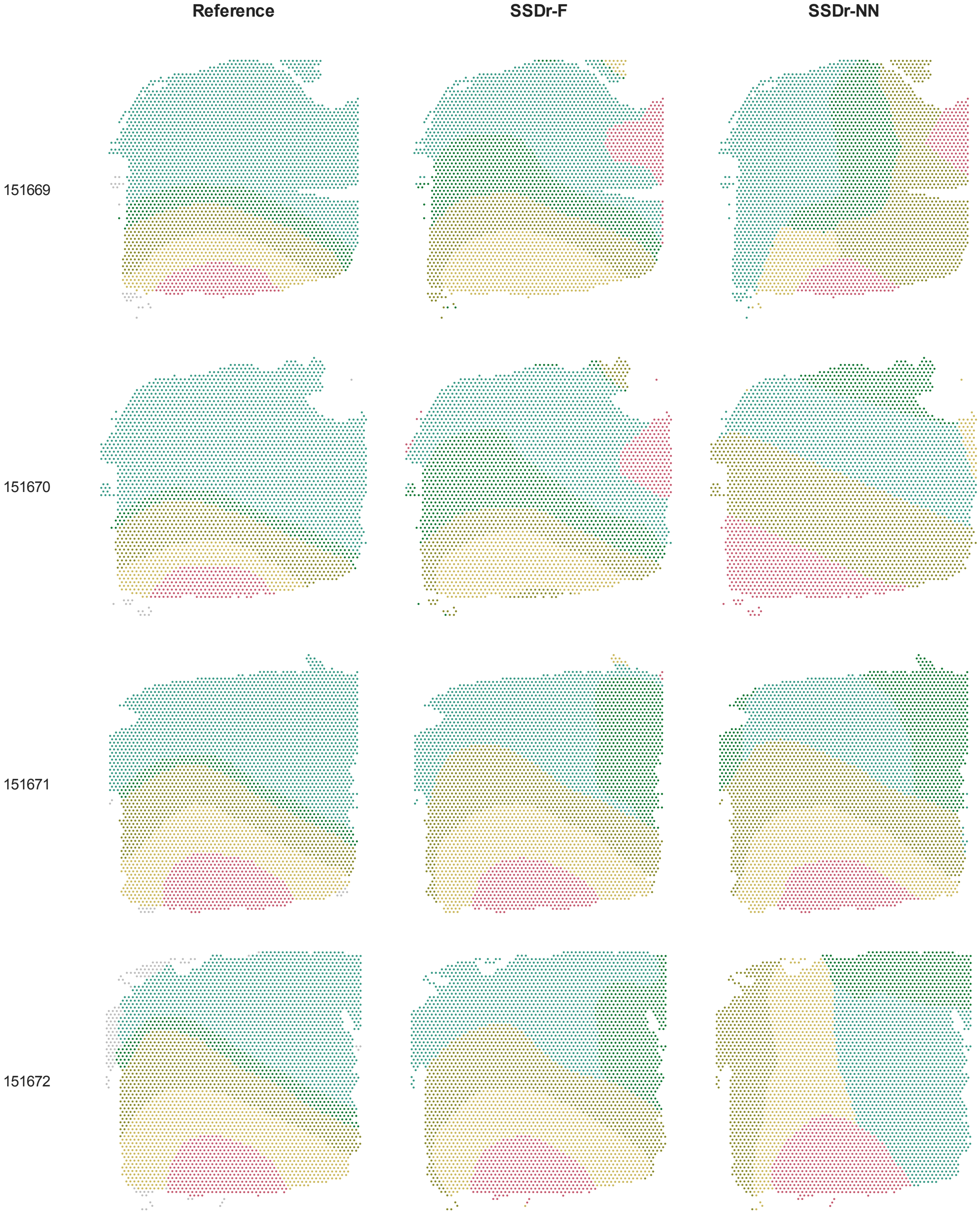}
\caption{SSDr-F and SSDr-NN clustering results in DLPFC sections 151669--151672.}
\label{fig:supp_dlpfc_all12_g2}
\end{figure}

\clearpage

\begin{figure}[H]
\centering
\includegraphics[page=3,width=\linewidth,height=0.84\textheight,keepaspectratio]{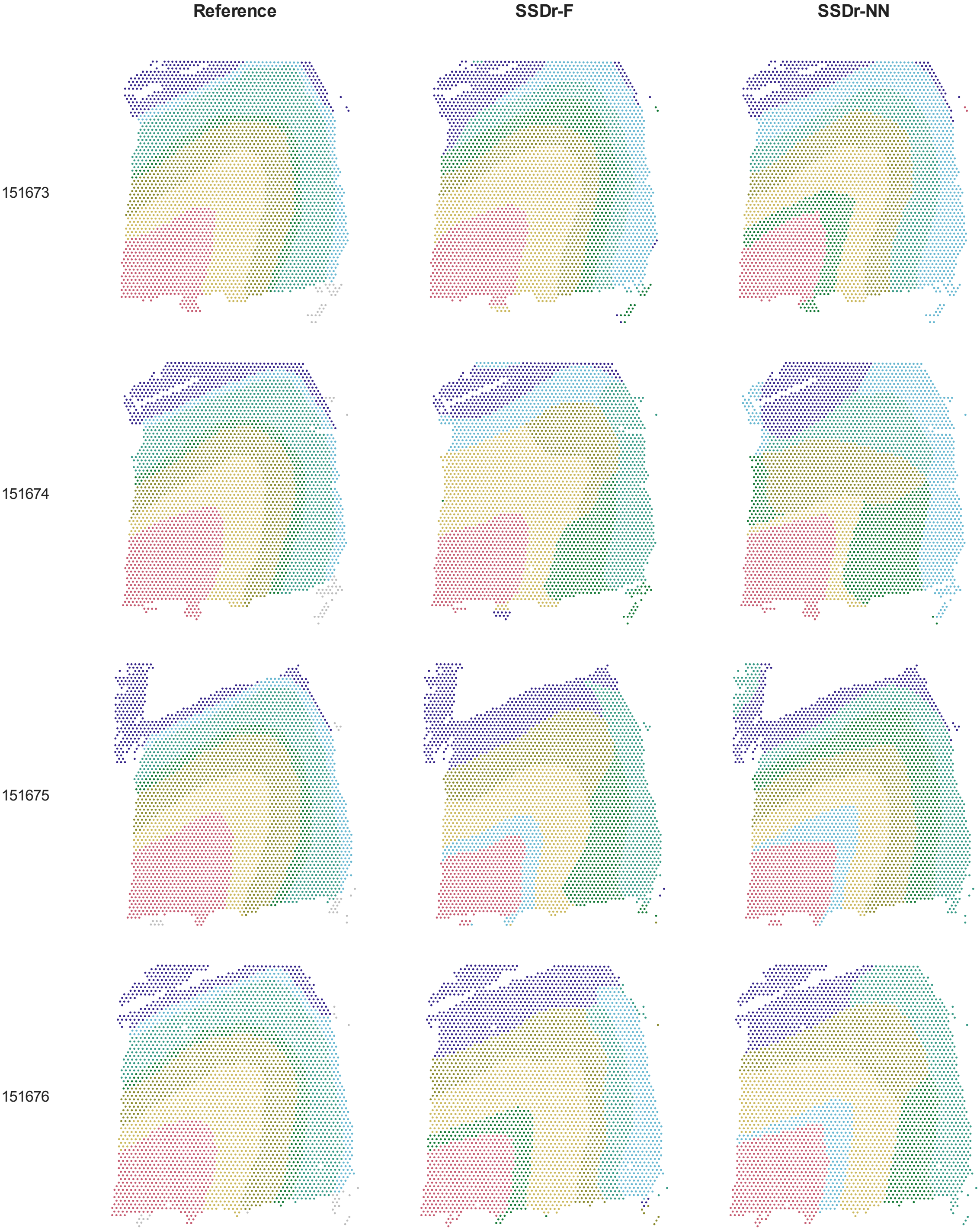}
\caption{SSDr-F and SSDr-NN clustering results in DLPFC sections 151673--151676.}
\label{fig:supp_dlpfc_all12_g3}
\end{figure}

\clearpage

\begin{figure}[H]
\centering
\includegraphics[page=1,width=\linewidth,height=0.84\textheight,keepaspectratio]{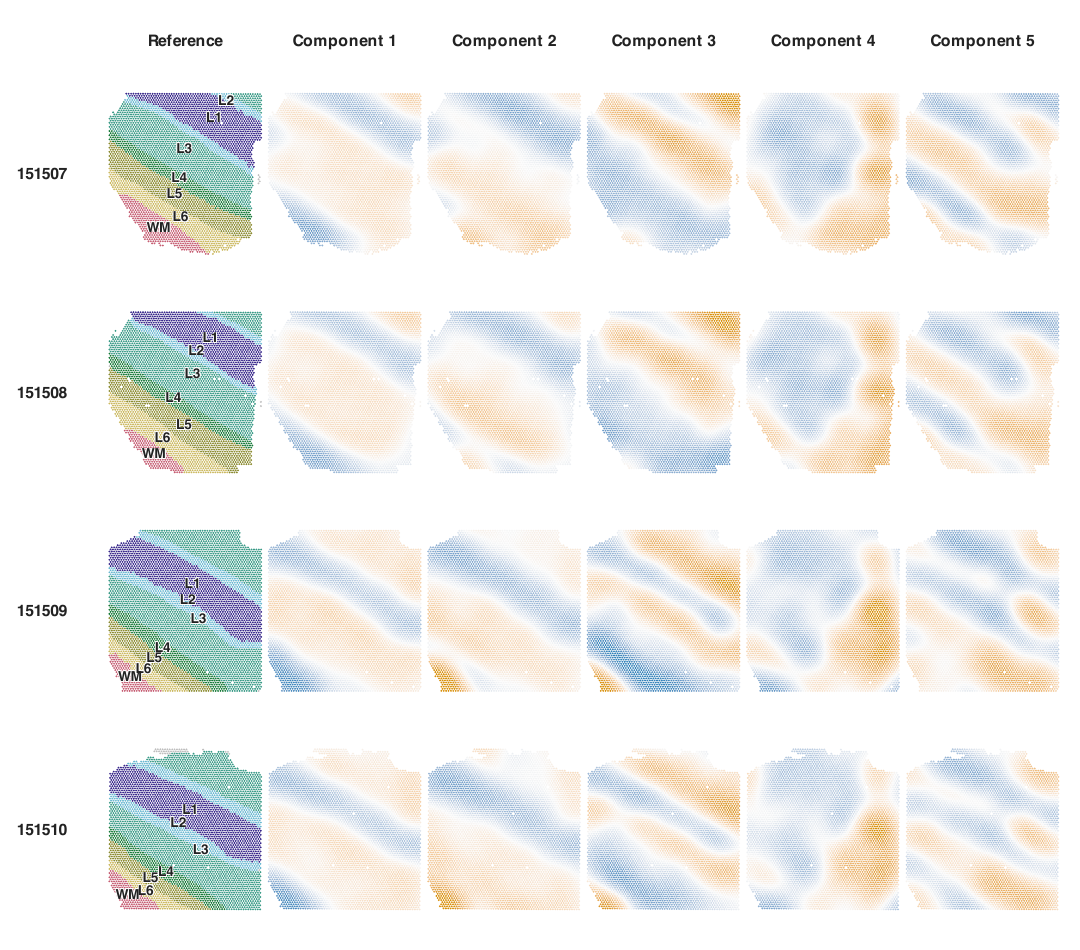}
\caption{Joint SSDr-F embeddings in DLPFC sections 151507--151510.}
\label{fig:supp_joint_all12_g1}
\end{figure}

\clearpage

\begin{figure}[H]
\centering
\includegraphics[page=2,width=\linewidth,height=0.84\textheight,keepaspectratio]{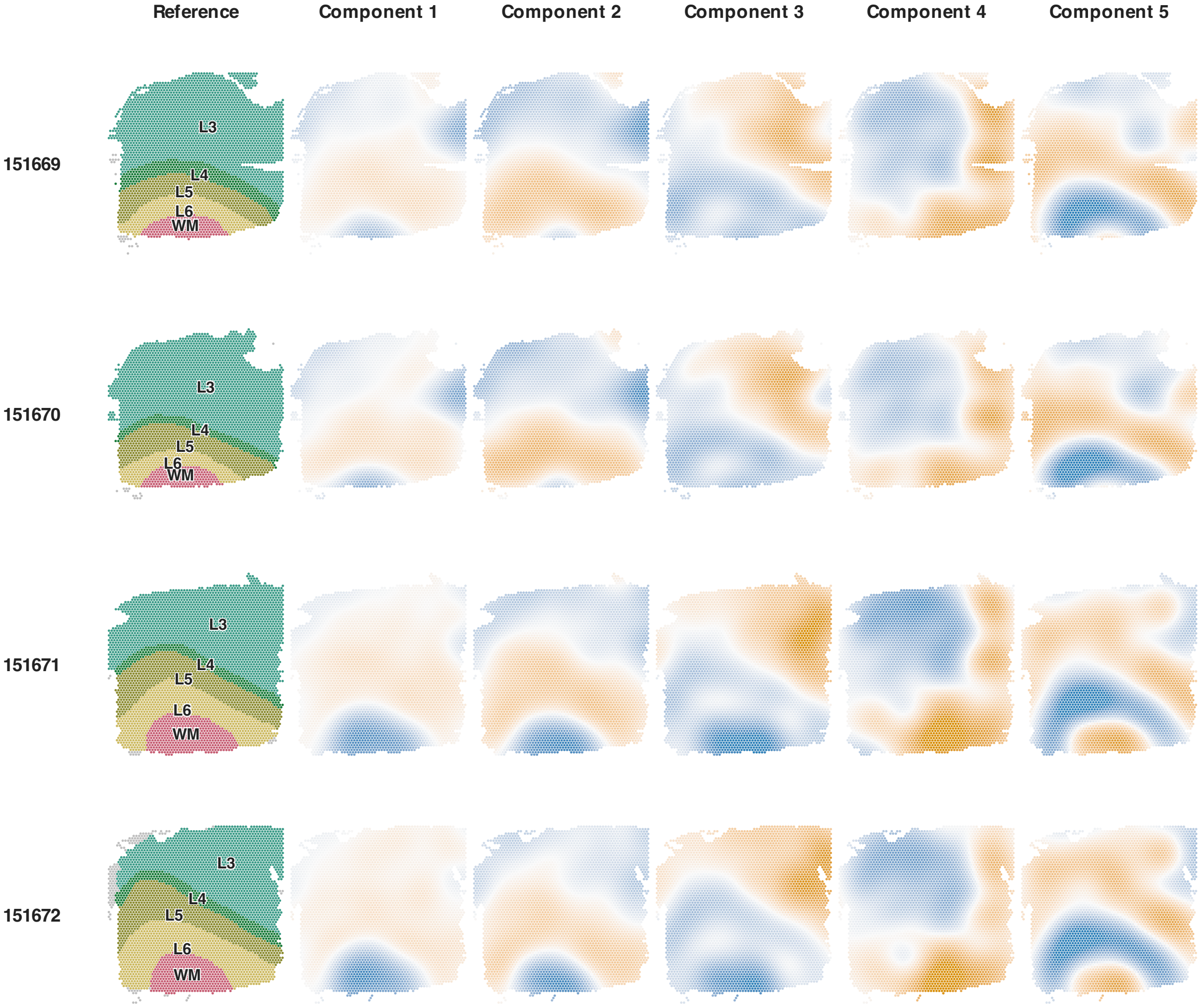}
\caption{Joint SSDr-F embeddings in DLPFC sections 151669--151672.}
\label{fig:supp_joint_all12_g2}
\end{figure}

\clearpage

\begin{figure}[H]
\centering
\includegraphics[page=3,width=\linewidth,height=0.84\textheight,keepaspectratio]{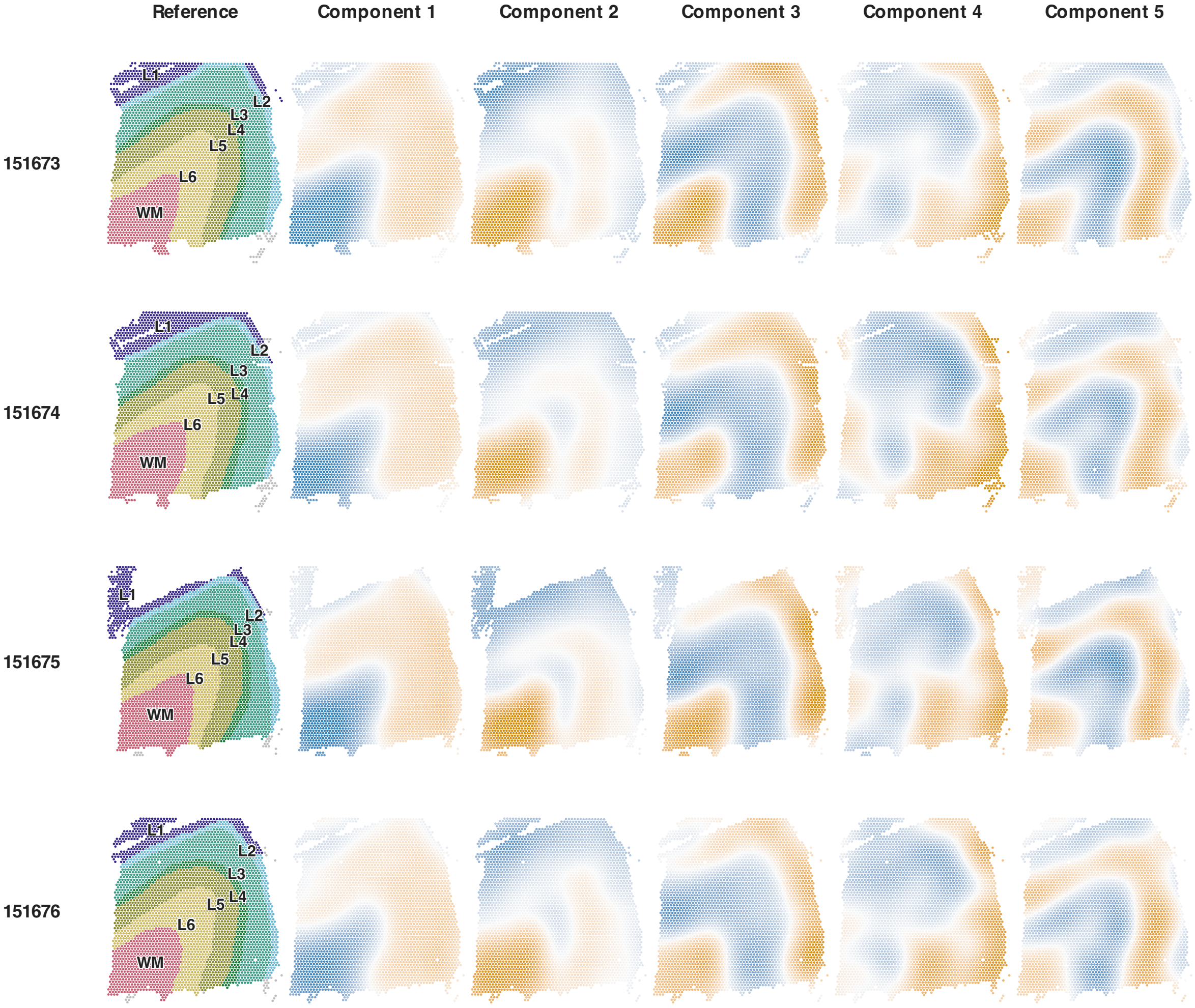}
\caption{Joint SSDr-F embeddings in DLPFC sections 151673--151676.}
\label{fig:supp_joint_all12_g3}
\end{figure}